\documentclass[aps,prb,reprint,superscriptaddress,amsmath,amssymb,floatfix]{revtex4-2}
\usepackage{graphicx}
\usepackage{array}
\usepackage{bm}
\usepackage{amsmath}
\usepackage{xcolor}
\usepackage[colorlinks=true,linkcolor=blue,citecolor=blue,urlcolor=blue]{hyperref}
\graphicspath{{./}{figures/}}
\begin{document}

\title{Pauli blockade as an optical selection rule: Shift-current spectroscopy of the valley phase in silicon quantum dots}

\author{Shivam Maharaj}
\affiliation{Department of Electrical Engineering, Indian Institute of Technology Bombay, Mumbai 400076, India}
\author{Jaspreet Singh}
\affiliation{Department of Electrical Engineering, Indian Institute of Technology Bombay, Mumbai 400076, India}
\author{Ashwin A. Tulapurkar}
\affiliation{Department of Electrical Engineering, Indian Institute of Technology Bombay, Mumbai 400076, India}
\author{Bhaskaran Muralidharan}
\thanks{Corresponding author: bm@ee.iitb.ac.in}
\affiliation{Department of Electrical Engineering, Indian Institute of Technology Bombay, Mumbai 400076, India}
\date{\today}
\begin{abstract}
Interdot charge transitions in silicon quantum-dot arrays are routinely probed with microwave photons, yet absorption and dispersive readout record the optical transition without tracking the charge displacement.  We introduce shift-current spectroscopy for gate-defined quantum-dot arrays, in which each optical line is a single interdot charge transfer with a weight, which decides whether charge moves, and a shift vector, which states how far and in which direction. The shift current, probed by the zero-bias dc photocurrent usually studied in crystals without inversion symmetry, records both, since each absorbed photon displaces charge by a shift vector - a quantum-geometric quantity set by the difference of the Berry connections of the final and initial states. Using exact diagonalization of a two-valley silicon dot chain with long-range Coulomb interactions, we show that the shift vector reverses sign where the $(0,2)$ and $(1,1)$ configurations cross, much as the Seebeck coefficient does at charge neutrality, whereas absorption stays positive. Pauli blockade becomes an optical selection rule. In spin-polarized pairs it closes the valley-keeping transfer, and only the valley-switching line survives, with weight $\propto\sin^2(\Delta\varphi/2)$. The ratio of polarized and singlet weights thus reads out the interdot valley phase $\Delta\varphi$ at fixed detuning without lever-arm calibration, and staggered plunger detunings place every pair of an array on one spectrum. Shift currents thereby emerge as a signed, geometric probe of charge, spin and valley wherever light transfers charge between localized sites.
\end{abstract}
\maketitle

\section{Introduction}
\label{sec:intro}

In a crystal lacking inversion symmetry, uniform illumination generates a diode-like current without any junction or built-in field~\cite{TokuraNagaosa2018}. Of the two microscopic origins of this bulk photovoltaic effect at second order in the optical field, the shift current arises from the real-space displacement of the carrier during the interband transition, whereas the injection current arises from the difference of carrier velocities in the two bands~\cite{vonBaltzKraut1981,Sipe2000,Ahn2020}. When a photon promotes an electron, the center of its wave packet jumps by the shift vector
\begin{equation}
R_{n0}=\partial_k\phi_{n0}+\mathcal A_n-\mathcal A_0,
\label{eq:Rintro}
\end{equation}
which is the difference of the Berry connections $\mathcal A_{n,0}$ of the final and initial states, corrected by the derivative of the phase $\phi_{n0}$ of the transition dipole~\cite{vonBaltzKraut1981,Sipe2000,MorimotoNagaosa2016}. The current is hence the transition rate, $\propto|X_{n0}|^2$, times this displacement. While absorption measures $|X_{n0}|^2$ alone, the shift current also records a sign and a length, and thereby offers a direct probe of the quantum geometry of the states involved~\cite{MorimotoNagaosa2016,NagaosaMorimoto2017,Ahn2020,Ahn2022,MorimotoKitamuraNagaosa2023,Avdoshkin2025,Bradlyn2026}. \\
\indent Polarization-resolved terahertz photocurrents have probed quantum geometry and interactions in magic-angle twisted bilayer graphene~\cite{KrishnaKumar2025}, while quantum twisting microscopy offers a momentum-resolved probe of quantum geometry~\cite{PupimScheurer2026}. The shift current has been extensively pursued for energy conversion and photodetection ~\cite{YoungRappe2012,Tan2016,Cook2017} in various systems \cite{Zhang2019WS2,Osterhoudt2019} with various resolutions and scales~\cite{Sotome2019,Burger2019}. \\
\indent  Many-body generalizations connect correlated states through a flux twist~\cite{Resta2024,Hu2026}, and hence, the shift current of correlated insulators has also been studied~\cite{Kaneko2021}, including the spinon shift current of a quantum spin chain~\cite{Yamashita2026}, and a dc shift current that can flow from a local excitation~\cite{IshizukaNagaosa2017}. The shift current flows even when all states are localized, provided the relaxation does not retrace the excitation~\cite{IshizukaNagaosa2021}. Similarly, in organic crystal TTF-CA, it has been attributed to charge transfer between neighboring molecules~\cite{Nakamura2017}, an elementary process that involves only a few strongly interacting electrons rather than extended bands, while bound excitons carry a shift current of their own~\cite{MorimotoNagaosaExciton2016}. \\
\indent Gate-defined quantum-dot arrays typically fabricated for semiconductor quantum computing applications \cite{Burkard2023} realize this situation under full experimental control. Their on-site energies, tunneling and interactions are set by gate voltages~\cite{Zwanenburg2013,Hensgens2017,Burkard2023}, dimerized chains realize the Rice--Mele model, and their charge-transfer transitions lie at sub-terahertz frequencies. This control potentially can turn the shift current from an energy-conversion effect into a spectroscopic tool. In this work, we introduce shift-current spectroscopy as a technique for gate-defined quantum dots. Since every optical line of a dot array is a single interdot tunneling event, we show that the shift spectrum resolves which tunneling processes the spin and valley states of the dots permit, and how far, and in which direction, each of them moves charge. In silicon dots, it reads out the interdot valley phase from the ratio of two line weights at fixed detuning, and hence without the gate lever arm, detector gain, or model fit that readout spectroscopy requires, in which the detuning of each pair is swept through its anticrossings. \\
\begin{figure*}[!t]
\includegraphics[width=0.98\textwidth]{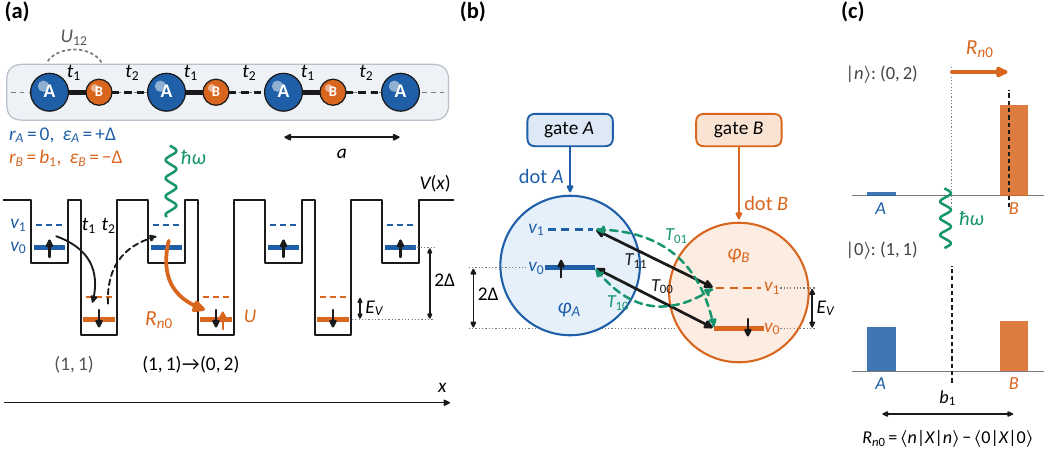}
\caption{Preliminaries. (a)~Dimerized chain of \eqref{eq:H}: dots $A$ ($\epsilon_A=+\Delta$) and $B$ ($\epsilon_B=-\Delta$) at separation $b_1$, coupled by $t_1$ (solid) within and $t_2$ (dashed) between dimers, with intradimer repulsion $U_{12}$. Bottom: confining potential with valley levels $v_0$ and $v_1$ in each dot and the optical charge transfer $(1,1)\to(0,2)$, with shift vector $R_{n0}$. (b)~One dimer, with the levels of dot $A$ raised and those of dot $B$ lowered by the detuning $2\Delta$. Each bond $t_{\ell}$ is a valley tunneling matrix $T^{(\ell)}_{v'v}$ \eqref{eq:T}, and the arrows show its elements for the intradimer bond $t_1$. Solid black arrows are valley-keeping tunneling, $|T_{00}|=|T_{11}|=t_1|\cos(\Delta\varphi/2)|$, and dashed green arrows are valley-switching tunneling, $|T_{10}|=|T_{01}|=t_1|\sin(\Delta\varphi/2)|$. (c)~Shift vector of one dimer, $R_{n0}=\langle n|X|n\rangle-\langle0|X|0\rangle$ \eqref{eq:Ropen}: bars show $\langle n_A\rangle$ and $\langle n_B\rangle$ in the $(1,1)$ ground state and the $(0,2)$ final state at the operating point, and the dotted lines their centers of charge.}
\label{fig:model}
\end{figure*}
\indent Furthermore, what quantum dots add to this picture, and what has not been examined in the context of shift currents, is the electron spin. In the two-electron space of the double quantum dot (DQD), the elementary optical process is a charge transfer between two singly occupied dots, $(1,1)\to(0,2)$ in the notation $(n_A,n_B)$. This leaves two electrons on one dot, which the Pauli principle permits only if the $(1.1)$ pair is in the spin singlet state. In semiconductor DQDs, this is the well known Pauli spin blockade (PSB) \cite{MuralidharanDatta2007}, which is a standard for spin readouts~\cite{Zwanenburg2013,Tagliaferri2018,King2026}. Near the resonance of $(1,1)$ and $(0,2)$, the singlet anticrosses its $(0,2)$ partner and can move onto one dot, whereas the triplet has no $(0,2)$ partner and remains in $(1,1)$. A slow detuning sweep hence converts spin into charge, and in transport a loaded triplet stops the current~\cite{MuralidharanDatta2007}. Since an optical transition across the anticrossing is a single interdot tunneling event, the shift spectrum inherits the blockade: each anticrossing appears as a line whose weight is set by the anticrossing gap and whose shift vector is the charge that a slow sweep would move.

In silicon, the valley degree of freedom offers a way around this blockade, which is controlled by the valley phase~\cite{Zwanenburg2013,Tagliaferri2018,King2026}. The phase difference $\Delta\varphi$ between neighboring dots originates from atomic-scale interface steps and alloy disorder, and varies from dot to dot~\cite{Wuetz2022,Losert2023}. It enters interdot tunneling directly, splitting the bare coupling into an intravalley part $t\propto|\cos(\Delta\varphi/2)|$ and an intervalley part $t'\propto|\sin(\Delta\varphi/2)|$. The intervalley part allows a triplet to reach the $(0,2)$ state with one electron in the upper valley, which lies higher by the valley splitting $E_V$. The valley splitting therefore also bounds the window of PSB readout. Together with the valley splittings of the two dots (denoted $E_L$ and $E_R$ in Refs.~\cite{BurkardPetta2016,Mi2017}, and $E_V^A$ and $E_V^B$ here), these couplings fix the low-energy spectrum of a silicon DQD.

Several techniques now access these quantities. In circuit quantum electrodynamics, a DQD dipole-coupled to a superconducting resonator imprints its valley--orbit avoided crossings on the cavity transmission, so that $E_L$, $E_R$, $t$ and $t'$ can be read out dispersively without a magnetic field~\cite{BurkardPetta2016}. In a Si/SiGe DQD, this yielded $E_L=E_R=51\pm3~\mu$eV and $t/t'\approx1.4$, with an uncertainty several times smaller than that of magnetospectroscopy~\cite{Mi2017}. Since $t'/t=|\tan(\Delta\varphi/2)|$, the ratio of the two couplings fixes the valley phase. Gate and charge-sensing spectroscopy have tracked the intervalley tunnel coupling across a silicon triple dot~\cite{Borjans2021} and yielded the complete set of tunnel and valley couplings of a DQD~\cite{King2026}. Conveyor-mode shuttling of an electron along a channel maps the valley splitting~\cite{Volmer2024} and, combined with the valley-dependent $g$ factor, reconstructs the complex intervalley coupling $\Delta_v=|\Delta_v|e^{i\phi}$ with nanometer resolution~\cite{Volmer2026,Woods2026}.

Each of these approaches, however, addresses one dot pair at a time, through a dedicated resonator or charge sensor, or requires a shuttling channel and long spin sequences. Dispersive readout and transport through the PSB anticrossings, whose singlet and triplet gaps scale as $|\cos(\Delta\varphi/2)|$ and $|\sin(\Delta\varphi/2)|$, also share a common procedure: both sweep each pair's detuning through these anticrossings and extract $\Delta\varphi$ from a model fit that requires the gate lever arm, together with the charge--photon coupling and cavity loss, or the lead couplings and relaxation rates. Shift-current spectroscopy supplies what these lack. It probes the same anticrossings vertically, at fixed detuning, leaving every pair in its $(1,1)$ operating configuration. It reads out many pairs from a single spectrum. Its valley readout is a ratio of weights and is hence free of instrumental calibration, namely the drive power, the dipole coupling, the detection gain and the gate lever arm. Finally, its signal is signed, so that it also reports the charge configuration and the quantum geometry of the transfer. Related spin--valley blockades also occur in bilayer-graphene and transition-metal dichalcogenide dots~\cite{Mukherjee2023}.

To place these aspects on a quantitative footing, we describe a dimerized quantum-dot chain by a two-valley extended Hubbard model with long-range Coulomb interactions, as schematized in Fig.~\ref{fig:model}, and compute its many-body shift current via exact diagonalization (ED). An isolated dimer, the DQD itself, provides the leading-order theory and can be solved by hand, while the chain tests it.

\begin{figure}[t]
\includegraphics[width=\columnwidth]{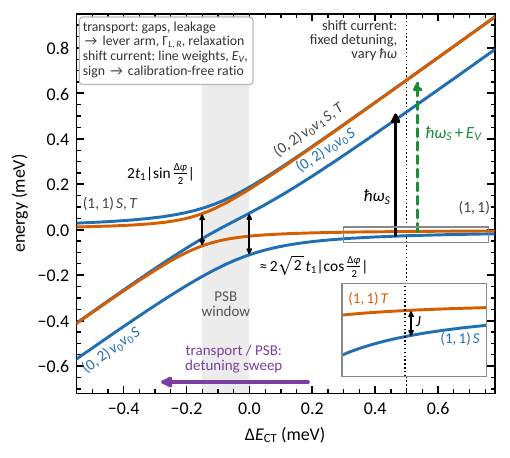}
\caption{Shift-current versus transport spectroscopy. Levels of one dimer against detuning at $\Delta\varphi=\pi/2$ ($t_1=0.1$~meV, $E_V=0.15$~meV): singlets blue, triplets orange, PSB window shaded. Transport sweeps the detuning through the anticrossings (horizontal arrow), whereas shift-current spectroscopy fixes it at the $(1,1)$ operating point (dotted line) and varies the photon energy (vertical arrows, solid for valley keeping and dashed for valley switching). The inset enlarges the $(1,1)$ pair at the operating point, where the singlet lies below the triplet by the exchange $J$.}
\label{fig:psb}
\end{figure}

Our analysis establishes that the shift response separates into two parts with distinct physics. The shift vector states how far, and in which direction, light moves charge. It is fixed by the charge configuration: at the $(1,1)$--$(0,2)$ resonance absorption is maximal but no charge moves, and the shift vector reverses sign across it. The spectral weight, on the other hand, decides whether charge moves at all, and it obeys exact spin and valley selection rules. With one orbital per dot, it vanishes in the spin-polarized state and is proportional to the singlet probability of each dot pair. In silicon, the second valley lifts this blockade. The valley-keeping and valley-switching charge-transfer lines, which are the optical images of the singlet and triplet anticrossings, carry weights proportional to $\cos^2(\Delta\varphi/2)$ and $\sin^2(\Delta\varphi/2)$, and an in-plane magnetic field isolates the valley-switching line, so that the Zeeman contrast of the response determines $|\Delta\varphi|$.

Figure~\ref{fig:psb} contrasts the two approaches for a single dimer. Transport and PSB readout sweep the detuning through the singlet and triplet anticrossings, whereas shift-current spectroscopy holds the dimer at its $(1,1)$ operating point and varies the photon energy, so that the valley-keeping line originates from the singlet anticrossing and the valley-switching line from the triplet one.

This paper is organized as follows. Section~\ref{sec:model_formalism} introduces the model and the many-body shift current. For an isolated dimer, the formalism reduces to an exact identity, \eqref{eq:Xdimer}: every optical transition is a single tunneling event, and its shift vector is the charge that event moves. Section~\ref{sec:results} presents the results. Section~\ref{sec:rules} builds on this identity to derive the spin and valley selection rules by hand and to connect them with the anticrossings of PSB readout, and Sec.~\ref{sec:lines} turns them into closed-form weights for the two charge-transfer lines. The ED results then test these predictions one degree of freedom at a time: the charge configuration in Sec.~\ref{sec:charge}, which fixes the sign of the shift vector, the spin in Sec.~\ref{sec:blockade}, which blocks the weight, and the valley in Sec.~\ref{sec:valley}, which lifts the blockade in proportion to $\sin^2(\Delta\varphi/2)$ and yields the readout of every pair. Section~\ref{sec:detection} discusses the drive and how the response can be detected, and Sec.~\ref{sec:discussion} its range of validity. Derivations, supporting results and numerical checks are collected in Appendices~\ref{app:grp:model}--\ref{app:sec:valid}, which open with the flow chart of the calculation in Fig.~\ref{fig:flow}.

\section{Model and shift current}
\label{sec:model_formalism}

\subsection{Two-valley quantum-dot chain}
\label{sec:model}
We consider a chain of $N_d$ dimers at one electron per dot, as schematized in Fig.~\ref{fig:model}(a). Dot $A_{q}$ sits at $x_{A_{q}}=qa$ and dot $B_{q}$ at $x_{B_{q}}=qa+b_1$, with $b_1=0.4a$, and we label the dots by $\ell=2q$ ($A_{q}$) and $\ell=2q+1$ ($B_{q}$). The Hamiltonian is the two-valley extended Hubbard model
\begin{align}
H ={}& \sum_{\ell v\sigma}\big[(-1)^\ell\Delta + E_V\,\delta_{v v_1}\big]\,n_{\ell v\sigma} \nonumber\\
     &-\sum_{\ell\sigma}\sum_{vv'}\big(T^{(\ell)}_{v'v}\,c^\dagger_{\ell+1,v'\sigma}c_{\ell v\sigma}+\text{H.c.}\big) \nonumber\\
     &+U\sum_{\ell v} n_{\ell v\uparrow}n_{\ell v\downarrow} + U'\sum_{\ell} n_{\ell v_0}n_{\ell v_1} \nonumber\\
     &+U_{12}\sum_{q} n_{2q}\,n_{2q+1} - g\mu_B B\,S^z .
\label{eq:H}
\end{align}
Here, $c^\dagger_{\ell v\sigma}$ ($c_{\ell v\sigma}$) creates (annihilates) an electron with spin $\sigma$ in valley $v\in\{v_0,v_1\}$ of dot $\ell$, $n_{\ell v\sigma}=c^\dagger_{\ell v\sigma}c_{\ell v\sigma}$, $n_{\ell v}=\sum_\sigma n_{\ell v\sigma}$, and $n_{\ell}=\sum_{v}n_{\ell v}$ is the occupation of dot $\ell$. Plunger gates set the on-site energies $\epsilon_A=+\Delta$ and $\epsilon_B=-\Delta$, and $E_V$ is the valley splitting. The terms $U$ and $U'$ are the charging energies of two electrons in the same and in different valleys. We take $U'=U$, a valley-independent charging energy, as justified in Appendix~\ref{app:sec:model}, and treat the general on-site interaction in Appendix~\ref{app:sec:Hint}. The term $U_{12}$ is the intradimer Coulomb repulsion, and the last term is the Zeeman energy of the total spin $S^z$. Tunneling conserves spin, and spin--orbit coupling is discussed in Sec.~\ref{sec:discussion}.

Each dot $\ell$ hosts two valley states built from the bulk minima $|{\pm z}\rangle$, $|v_s\rangle=(|{+z}\rangle+s\,e^{i\varphi_{\ell}}|{-z}\rangle)/\sqrt{2}$, with $s=+1$ for $v_0$ and $s=-1$ for $v_1$, as depicted for one dimer in Fig.~\ref{fig:model}(b). The interdot barrier conserves the bulk valley index with amplitude $t_{\ell}$, which, projected onto the local valley bases, gives (see Appendix~\ref{app:sec:T})
\begin{equation}
T^{(\ell)}_{v'v}=\frac{t_{\ell}}{2}\Big(1+s_{v'}s_v\,e^{i(\varphi_{\ell}-\varphi_{\ell+1})}\Big),
\label{eq:T}
\end{equation}
with $t_{\ell}=t_1$ on intradimer bonds ($\ell$ even) and $t_2$ on interdimer bonds ($\ell$ odd). Valley-keeping ($v'=v$) and valley-switching ($v'\neq v$) tunneling thus have magnitudes $t_{\ell}|\cos(\Delta\varphi_{\ell}/2)|$ and $t_{\ell}|\sin(\Delta\varphi_{\ell}/2)|$, where $\Delta\varphi_{\ell}=\varphi_{\ell}-\varphi_{\ell+1}$. We take $\varphi_{A_{q}}=\varphi_A$ and $\varphi_{B_{q}}=\varphi_B$, so that the bond phase is $\Delta\varphi\equiv\varphi_A-\varphi_B$ within a dimer and $-\Delta\varphi$ between dimers.

In devices, the valley phases vary randomly from dot to dot, and uniform phases are hence a choice of clarity rather than an assumption of the readout. Since the readout is a property of each dot pair, the lines of each pair are set by its own intradimer phase $\Delta\varphi_{q}$ and the phases of the weak interdimer bonds barely enter (see Appendix~\ref{app:sec:random}). For $\Delta\varphi=0$, $T^{(\ell)}_{v'v}=t_{\ell}\delta_{vv'}$: every electron keeps its valley, the ground state and all optically accessible states lie in the all-$v_0$ sector, and \eqref{eq:H} reduces exactly to the single-orbital extended Hubbard chain (see Appendix~\ref{app:sec:reduction}).

We use one set of silicon-like parameters throughout: $t_1=0.1$, $t_2=0.02$, $\Delta=1$, $U_{12}=0.5$ and $E_V=0.15$ (all in meV), with $g=2$. The on-site repulsion $U$ sets the charge configuration. We scan it in Sec.~\ref{sec:charge} and otherwise work at the operating point $U=3$~meV.

Two complementary systems are employed. The isolated dimer is an open DQD, solved analytically in Sec.~\ref{sec:rules} and exactly for the checks quoted there. All chains have open ends, as in a device. At $\Delta\varphi=0$ the single-orbital reduction gives access to three and four dimers, whereas with two valleys we treat two dimers (Hilbert-space dimension 784 at $S^z=0$). At the operating point, where $t_2/\Delta E_{\rm CT}=0.04$, the dimer is the leading-order theory of the chain: the valley readout of Sec.~\ref{sec:valley} is already a property of one dot pair, while the chain supplies the collective spin physics of Sec.~\ref{sec:blockade} and controls interdimer and finite-size effects.

\subsection{Shift current and shift weight}
\label{sec:shift}

We drive the chain with a field $E(t)=E_0\cos\omega t$ polarized along it. Applying Fermi's golden rule, the rate of transitions from the ground state $|0\rangle$ to an eigenstate $|n\rangle$ is $(\pi e^2E_0^2/2\hbar)|X_{n0}|^2\delta(\hbar\omega-E_n+E_0)$. If each excitation displaces charge by $R_{n0}$, light builds up polarization at the rate $dP/dt=-(\pi e^3E_0^2/2\hbar)\,S(\omega)$ (see Appendix~\ref{app:sec:shift}), where
\begin{equation}
S(\omega)=\frac{1}{L}\sum_n |X_{n0}|^2R_{n0}\,\delta(\hbar\omega-E_n+E_0).
\label{eq:S}
\end{equation}
Each line hence carries a weight $|X_{n0}|^2$, which decides whether charge moves, and a shift vector $R_{n0}$, which states how far and in which direction. Integrating over frequency, we now define the shift weight
\begin{equation}
W\equiv\int S(\omega)\,d(\hbar\omega)=\frac{1}{L}\sum_n W_{n0},
\label{eq:W}
\end{equation}
where $W_{n0}\equiv|X_{n0}|^2R_{n0}$ is the weight of line $n$ and $L=N_da$ is the length of a chain of $N_d$ dimers. Absorption, $\propto\sum_n|X_{n0}|^2$, is always positive, whereas $W$ carries the sign of the charge transfer.

Up to the prefactor, $S(\omega)$ is the resonant part of the second-order dc conductivity $\sigma^{(2)}(0;\omega,-\omega)$, $\sigma^{(2)}_{\rm res}(0;\omega,-\omega)=-(\pi e^3/2\hbar)\,S(\omega)$, a dc response in which $\omega$ is the frequency of the drive. It is hence the shift-current analog of the absorptive susceptibility $\mathrm{Im}\,\chi^{(1)}(\omega)\propto\sum_n|X_{n0}|^2\delta(\hbar\omega-E_n+E_0)$, with the shift vector weighting each line. The off-resonant part of $\sigma^{(2)}$ gives a rectified polarization rather than a dc current and is not considered here.

Equation~\eqref{eq:S} is therefore a generation rate, the rate at which light displaces charge, and not by itself a steady current. Following Resta~\cite{Resta2024}, it is the slope of the induced polarization, which grows linearly in time, $P(t)=t\,dP/dt$, as the golden rule fills the excited states. The conditions on the drive, illustrated in Fig.~\ref{fig:drive}, and how this rate appears as a polarization or a current, are discussed in Sec.~\ref{sec:detection}.

\paragraph{Isolated dimer.}---To make the tunneling content of \eqref{eq:S} explicit, we begin with one dimer, with dot $A$ at $x_A$, dot $B$ at $x_B=x_A+b_1$ and occupations $n_A$ and $n_B$. The dipole operator is $X=\sum_{\ell} x_{\ell}n_{\ell}=x_An_\mathrm{tot}+b_1n_B$, where $n_\mathrm{tot}=n_A+n_B$ is the number of electrons on the dimer. Since $n_\mathrm{tot}$ is conserved, only $b_1n_B$ drives transitions, and $n_B$ changes only by interdot tunneling: $[n_B,H]=H_{A\to B}-H_{B\to A}$, with $H_{A\to B}=-\sum_{vv'\sigma}T_{v'v}\,c^\dagger_{Bv'\sigma}c_{Av\sigma}$ and $H_{B\to A}=H_{A\to B}^\dagger$. Hence (see Appendix~\ref{app:sec:Xhop})
\begin{equation}
\begin{aligned}
X_{n0}&=b_1\,\frac{\langle n|H_{A\to B}-H_{B\to A}|0\rangle}{E_0-E_n},\\
R_{n0}&=b_1\big(\langle n_B\rangle_n-\langle n_B\rangle_0\big).
\end{aligned}
\label{eq:Xdimer}
\end{equation}
The above illustrates that every optical transition is one interdot tunneling event, and since tunneling does not flip spin, the spin selection rules of the shift current are those of interdot tunneling. At $U=0$, $R_{n0}$ reduces to the single-particle displacement of the dimer, $R=-b_1\Delta/(\Delta^2+t_1^2)^{1/2}$.

\paragraph{Chains.}---For a chain with open ends, the isolated dimer included, the dots have definite coordinates and the position operator $X=\sum_\ell x_\ell n_\ell$ is well defined. Then
\begin{equation}
X_{n0}=\langle n|X|0\rangle,\qquad R_{n0}=\langle n|X|n\rangle-\langle0|X|0\rangle,
\label{eq:Ropen}
\end{equation}
which for one dimer is \eqref{eq:Xdimer}. The shift vector is therefore the change of the dipole of the chain between the initial and final states, and since the number of electrons is conserved, it does not depend on the choice of origin. This is \eqref{eq:Rintro} for localized states: the Berry connection of a state is its center of charge, while the phase of the transition dipole carries no position information. Degenerate final states are treated as one cluster $C$, for which $\sum_{n\in C}|X_{n0}|^2R_{n0}=\langle0|XP_CXP_CX|0\rangle-\langle X\rangle_0\langle0|XP_CX|0\rangle$, with $P_C$ the projector onto the cluster, independently of the basis chosen within it.

All quantities are evaluated via ED of \eqref{eq:H} on open chains of up to four dimers. For three and four dimers at $\Delta\varphi=0$ we work in the all-$v_0$ sector, which reproduces the full two-valley calculation (see Appendix~\ref{app:sec:reduction}). At $U=0$ the method reproduces the single-particle shift current (see Appendix~\ref{app:sec:valid}). On a ring, where $X$ is not defined, the shift vector follows instead from the flux twist of Resta~\cite{Resta1998,Resta2024}, which gives the same weights as the open chain to within 0.15--0.3\% at the operating point (see Appendix~\ref{app:sec:ring}).

\paragraph{Geometric content.}---The two factors of \eqref{eq:S} are the two basic objects of quantum geometry. Summed over final states, the weights give the quantum metric of the ground state, $\sum_n|X_{n0}|^2=\langle X^2\rangle_0-\langle X\rangle_0^2$, which is the fluctuation of its center of charge. The shift vector is a difference of Berry connections, which for an open chain are centers of charge. For a $(1,1)\to(0,2)$ line, with $s_0^2$ the $(0,2)$ weight of the initial state and $s_n^2$ the $(1,1)$ weight of the final state, \eqref{eq:Ropen} reads $R_{n0}=b_1(1-s_0^2-s_n^2)$: one hop length $b_1$, reduced by the charge already displaced by $(1,1)$--$(0,2)$ mixing in the two states.

The valley phase enters the tunneling amplitudes, and hence the eigenstates, but not the position operator. It changes how strongly charge moves, not how far (see Appendix~\ref{app:sec:texture}).

\begin{figure*}[!t]
\includegraphics[width=0.98\textwidth]{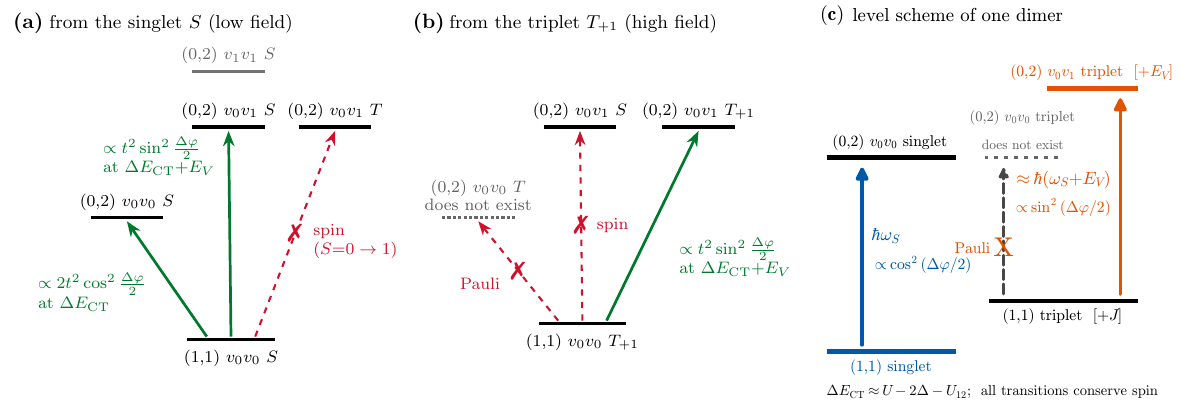}
\caption{Selection rules of one dimer. Optical charge transfers $(1,1)\to(0,2)$, where each arrow is one tunneling event from $A$ to $B$ \eqref{eq:Xdimer}: allowed (solid green, weights of \eqref{eq:ME}) or forbidden (dashed red). (a) From the singlet: valley keeping at $\approx\Delta E_{\rm CT}$ or switching at $\approx\Delta E_{\rm CT}+E_V$, while the triplet is excluded by spin. The $v_1v_1$ singlet (gray) is not reached by one hop. (b) From the triplet $T_{+1}$, the ground state for $g\mu_BB>J$: the $v_0v_0$ triplet does not exist (Pauli), and only valley switching into the $v_0v_1$ triplet remains. (c) Level scheme of one dimer: the singlet line at $\hbar\omega_S\approx\Delta E_{\rm CT}$ and, for the triplet, the blocked lower-valley transfer and the line at $\approx\hbar(\omega_S+E_V)$.}
\label{fig:transitions}
\end{figure*}

\section{Results}
\label{sec:results}

\subsection{Selection rules of a dimer}
\label{sec:rules}

Equation~\eqref{eq:Xdimer} hence turns the optical problem into a tunneling problem. We now examine which tunneling events are permitted by the charging energies and the Pauli principle.

\subsubsection{Charge-transfer gaps and final states}
\label{sec:gaps}
Without tunneling, the $(1,1)$ configuration has energy $\epsilon_A+\epsilon_B+U_{12}=U_{12}$ and $(0,2)$ has $2\epsilon_B+U=U-2\Delta$. For $U<2\Delta+U_{12}$, both electrons sit on the lower dot $B$, forming a band insulator of $(0,2)$ dimers. For $U>2\Delta+U_{12}$, the ground state is $(1,1)$, and the lowest charge transfer is the downhill $(1,1)\to(0,2)$, which costs (see Appendix~\ref{app:sec:model})
\begin{equation}
\Delta E_\mathrm{CT}=U-2\Delta-U_{12};
\label{eq:ECT}
\end{equation}
the uphill $(1,1)\to(2,0)$ costs $\Delta E'_\mathrm{CT}=\Delta E_\mathrm{CT}+4\Delta$ (0.5 and 4.5~meV at the operating point).

The Pauli principle fixes the final states (see Appendix~\ref{app:sec:states}). In $(0,2)$ the spatial state is symmetric. With both electrons in $v_0$, the valley state is also symmetric, so that the spin state must be the singlet: there is no $(0,2)\,v_0v_0$ triplet. With one electron in each valley, a singlet and a triplet both exist, raised by $E_V$. The resulting pathways from the $(1,1)$ ground configuration with both electrons in $v_0$ are schematized in Fig.~\ref{fig:transitions}. From the singlet $S$, light reaches the $(0,2)\,v_0v_0$ singlet at $\approx\Delta E_\mathrm{CT}$ by valley-keeping tunneling, or the $(0,2)\,v_0v_1$ singlet at $\approx\Delta E_\mathrm{CT}+E_V$ by valley switching, as shown in Fig.~\ref{fig:transitions}(a). From the polarized triplet $T_{+1}$, the ground state for $g\mu_BB>J$, the $v_0v_0$ channel is blocked and valley switching into the $(0,2)\,v_0v_1$ triplet is the only path, as shown in Fig.~\ref{fig:transitions}(b). Figure~\ref{fig:transitions}(c) collects these transitions in the level scheme of one dimer. To leading order in $t_1/\Delta E_\mathrm{CT}$, $|X_{n0}|^2\simeq b_1^2|\langle n|H_{A\to B}|0\rangle|^2/(\hbar\omega_{n0})^2$ with $\hbar\omega_{n0}=E_n-E_0$, and the matrix elements are (see Appendix~\ref{app:sec:ME})
\begin{equation}
\begin{aligned}
|\langle (0,2)\,v_0v_0,S|H_{A\to B}|S\rangle| &= \sqrt{2}\,t_1\left|\cos\frac{\Delta\varphi}{2}\right|,\\
|\langle (0,2)\,v_0v_1,S|H_{A\to B}|S\rangle| &= t_1\left|\sin\frac{\Delta\varphi}{2}\right|,\\
|\langle (0,2)\,v_0v_1,T_{+1}|H_{A\to B}|T_{+1}\rangle| &= t_1\left|\sin\frac{\Delta\varphi}{2}\right|.
\end{aligned}
\label{eq:ME}
\end{equation}
The factor $\sqrt{2}$ arises since either spin component of the singlet can hop, and the two add constructively. At $\Delta\varphi=0$, the singlet transfers charge at $\hbar\omega_S\approx\Delta E_\mathrm{CT}$ and the triplet is dark, as in a single-orbital dot.

\subsubsection{Valley-dependent exchange}
\label{sec:exchange}
The same amplitudes also set the exchange. Virtual hopping into $(0,2)$ and $(2,0)$ lowers the singlet through both channels of \eqref{eq:ME}, but the triplet only through valley switching, with the same amplitude and denominator. The intervalley contributions therefore cancel (see Appendix~\ref{app:sec:J}), giving
\begin{equation}
J\simeq 2t_1^2\cos^2\frac{\Delta\varphi}{2}
\left[\frac{1}{\Delta E_\mathrm{CT}}+\frac{1}{\Delta E'_\mathrm{CT}}\right].
\label{eq:J}
\end{equation}
For one dimer, the exact exchange is $J=0.041$~meV at $\Delta\varphi=0$, and the exact ratio $J(\pi/2)/J(0)=0.51$ is close to $\cos^2(\pi/4)=\frac{1}{2}$. A single amplitude, $t_1|\cos(\Delta\varphi/2)|$, thus sets both the strength of the singlet line and the field $J/g\mu_B$ at which the dark triplet becomes the ground state.

\subsubsection{Connection to Pauli spin blockade}
\label{sec:psb}
In transport and spin readout, the same rules appear as a dependence on detuning, as shown for one dimer in Fig.~\ref{fig:psb}. Near $\Delta E_{\rm CT}=0$, the $(1,1)$ and $(0,2)\,v_0v_0$ singlets anticross with gap $2\sqrt2\,t_1|\cos(\Delta\varphi/2)|$, while the triplets have no $(0,2)\,v_0v_0$ partner and cross without mixing. A slow sweep through the anticrossing therefore moves a singlet onto dot $B$ and leaves a triplet in $(1,1)$, which is the basis of PSB readout~\cite{Zwanenburg2013,King2026}. The $(0,2)\,v_0v_1$ triplet lies $E_V$ higher, so that the triplet anticrosses only at $\Delta E_{\rm CT}\approx-E_V$, with gap $2t_1|\sin(\Delta\varphi/2)|$. Beyond this detuning the blockade is lifted, which bounds the readout window by $E_V$. The optical lines, on the other hand, probe these anticrossings vertically, at fixed detuning. The valley-keeping line is the singlet anticrossing and the valley-switching line the triplet one. Each line carries the square of its coupling divided by $(\hbar\omega)^2$, and a shift vector equal to the charge that the adiabatic sweep would move, reduced by the residual mixing at finite detuning.

\subsubsection{General rules}
\label{sec:general}
These results rest on three rules that hold for spin-independent tunneling beyond one dimer (see Appendix~\ref{app:sec:rules}):
\begin{enumerate}\renewcommand{\labelenumi}{(\roman{enumi})}
    \item \textit{Spin conservation}: optical transitions connect only states of equal total spin, so the response separates into spin sectors.
    \item \textit{Blockade of polarized states}: with one orbital and one electron per site, a fully polarized state cannot transfer charge, and the shift current vanishes for any geometry, tunneling or interaction strength.
    \item \textit{Orbital-switching recovery}: a second valley or orbital lets a polarized state transfer charge, but only by switching tunneling, at an energy raised by $E_V$.
\end{enumerate}
Rule (ii) is the shift-response counterpart of the Pauli suppression of Hubbard-gap absorption~\cite{Oles2005}. Spin--orbit coupling relaxes all three rules.

\begin{figure*}[!t]
\centering
\includegraphics[width=\textwidth]{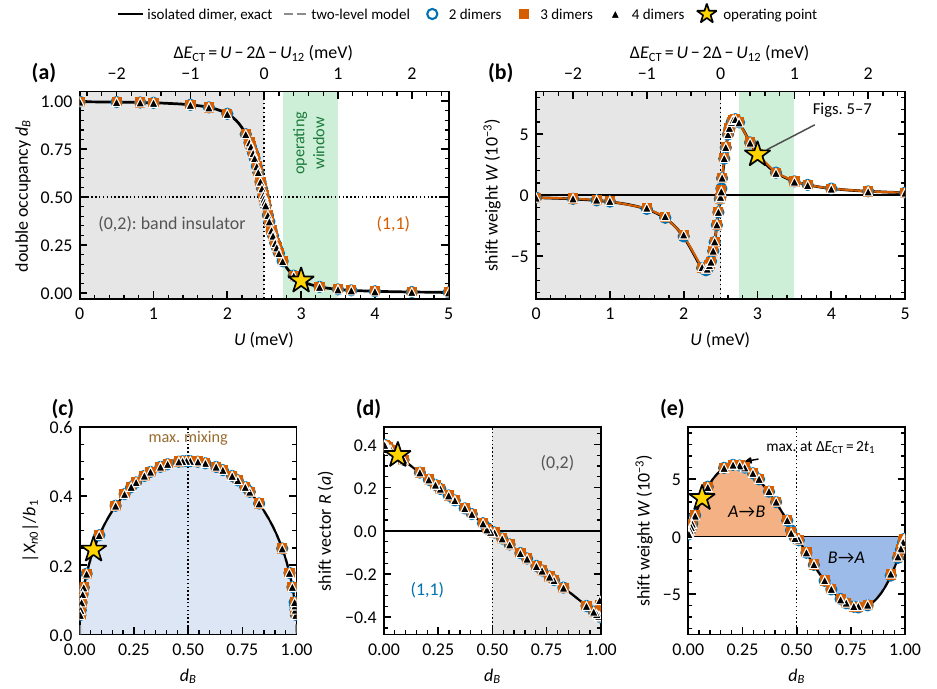}
\caption{Charge configuration and the sign of the response. Silicon chain at $\Delta\varphi=0$ ($t_1=0.1$, $t_2=0.02$, $\Delta=1$, $U_{12}=0.5$~meV). Top row: response of the chain against $U$ (bottom axis) and $\Delta E_{\rm CT}=U-2\Delta-U_{12}$ (top axis). Gray: band insulator of $(0,2)$ dimers, $U<2\Delta+U_{12}=2.5$~meV. Green: operating window $\Delta E_{\rm CT}\approx0.25$--$1$~meV. Star: operating point of Figs.~\ref{fig:pauli}--\ref{fig:silicon}, $U=3$~meV ($\Delta E_{\rm CT}=0.5$~meV, $d_B=0.06$). (a)~Ground-state double occupancy $d_B$ of dot $B$. (b)~Integrated shift weight $W$, which reverses sign at the charge crossover. Bottom row: the same data against $d_B$, with the exact isolated dimer (solid) and the two-level model (dashed), $|X_{n0}|=b_1\sqrt{d_B(1-d_B)}$, $R=b_1(1-2d_B)$ and $W=|X_{n0}|^2R=b_1^3d_B(1-d_B)(1-2d_B)$. (c)~Dipole matrix element of the dominant line, maximal at $d_B=\tfrac12$. (d)~Shift vector, which follows the charge configuration and vanishes at $d_B=\tfrac12$. (e)~Shift weight, positive for $A\to B$ transfer and negative for $B\to A$, with its maximum at $\Delta E_{\rm CT}=2t_1$. Symbols: open chains of two (circles), three (squares) and four (triangles) dimers.}
\label{fig:charge}
\end{figure*}

\subsection{Charge configuration and the sign of the response}
\label{sec:charge}

\subsubsection{Sign reversal at the charge crossover}
\label{sec:crossover}
Whereas the weight obeys the spin rules, the shift vector records the change of charge on dot $B$, so that its sign gives the direction of the transfer. As a first exposition on the charge configuration, Fig.~\ref{fig:charge}(a) shows the double occupancy $d_B$ of the lower dot against $U$. In the band insulator ($U<2.5$~meV) both electrons sit on dot $B$ and $d_B\to1$. As $U$ grows, $d_B$ falls to 0.06 at the operating point (star). The integrated shift weight, shown in Fig.~\ref{fig:charge}(b), is negative in the band insulator, where light moves an electron from $B$ to $A$ ($R=-0.40a$ at $U=0$, the single-particle value). It reverses sign at the charge crossover $U=2\Delta+U_{12}=2.5$~meV ($\Delta E_{\rm CT}=0$), and in the $(1,1)$ regime, where light moves an electron from $A$ to $B$, it is positive ($R=+0.35a$ at the operating point). Beyond its maximum, it decays as $(t_1/\Delta E_{\rm CT})^2$, since the ground state becomes purely $(1,1)$ and its optical coupling to $(0,2)$ weakens. The valley phase does not move the crossover (see Appendix~\ref{app:sec:cross}).

The bottom row of Fig.~\ref{fig:charge} separates the two factors of $W=|X_{n0}|^2R_{n0}$. As shown in Fig.~\ref{fig:charge}(c), the dipole matrix element of the dominant line is largest at $d_B=\tfrac12$, where $(1,1)$ and $(0,2)$ hybridize most strongly. The shift vector in Fig.~\ref{fig:charge}(d) instead tracks the charge configuration almost linearly and vanishes at $d_B=\tfrac12$: both hybridized states then carry the same charge on dot $B$. Their product, plotted in Fig.~\ref{fig:charge}(e), changes sign with the direction of the transfer and is largest at $\Delta E_{\rm CT}=2t_1$. The isolated dimer and a two-level model reproduce the chain results throughout, including the sign reversal at the crossover (see Appendix~\ref{app:sec:cross}).

At the crossover itself, $\Delta E_{\rm CT}=0$, the singlet eigenstates are the bonding and antibonding combinations of $(1,1)$ and $(0,2)$, split by the anticrossing gap $2\sqrt2\,t_1\approx0.28$~meV, the minimum of the optical gap (see Appendix~\ref{app:sec:cross}). Both hold $\langle n_B\rangle=\frac32$: the transition between them has the largest possible dipole, $|X_{n0}|^2=b_1^2/4$, yet moves no charge. Absorption, $\propto|X_{n0}|^2$, stays positive throughout and is maximal exactly where the shift response vanishes. Importantly, in the two-level model the weight $W=b_1^3d_B(1-d_B)(1-2d_B)$ is $b_1^3$ times the third cumulant of $n_B$ in the ground state, a two-valued variable equal to 2 with probability $d_B$. Absorption hence measures the variance, the quantum metric of Sec.~\ref{sec:shift}, while the shift response measures the skewness, which changes sign where the charge distribution is symmetric. The charge-transfer point thus plays the role that charge neutrality plays in thermoelectrics. Absorption, like the conductance, stays positive, whereas the shift response, like the Seebeck coefficient, measures the asymmetry of the charge fluctuations across the bond and changes sign where the dominant transfer reverses.

In practice, plunger gates tune $\Delta E_\mathrm{CT}$ through $\Delta$ at fixed $U$. The useful window is $\Delta E_\mathrm{CT}\approx0.25$--1~meV: below it the ground state departs from $(1,1)$ ($d_B\gtrsim0.15$), and above it the response falls off. All spectra below are computed at the operating point. This gate-controlled sign reversal is the quantum-dot analog of the neutral--ionic transition in charge-transfer crystals~\cite{Nakamura2017}.

\subsubsection{Weakly coupled dimers: two lines}
\label{sec:lines}
At the operating point, the chain is a set of weakly coupled dimers. For $t_2\ll\Delta E_\mathrm{CT}$, each dimer absorbs independently, and to leading order in $t_1/\Delta E_\mathrm{CT}$ the $(1,1)\to(0,2)$ response consists of two lines (see Appendix~\ref{app:sec:lines}),
\begin{equation}
S(\omega)\simeq W_\mathrm{keep}\,\delta(\hbar\omega-\hbar\omega_S)
+W_\mathrm{switch}\,\delta(\hbar\omega-\hbar\omega_V).
\label{eq:twoline}
\end{equation}
The valley-keeping line at $\hbar\omega_S\approx\Delta E_\mathrm{CT}$ ends in $(0,2)\,v_0v_0$ and is open only to singlets. The valley-switching line at $\hbar\omega_V\approx\hbar\omega_S+E_V$ ends in $(0,2)\,v_0v_1$ and is open to every spin state. Inserting \eqref{eq:ME}, the weights per unit length are
\begin{equation}
\begin{aligned}
W_\mathrm{keep}&\simeq\frac{2b_1^2t_1^2}{a}\cos^2\frac{\Delta\varphi}{2}\,
\frac{R_S}{(\hbar\omega_S)^2}\,P_S,\\
W_\mathrm{switch}&\simeq\frac{b_1^2t_1^2}{a}\sin^2\frac{\Delta\varphi}{2}\,
\frac{R_V}{(\hbar\omega_V)^2},
\end{aligned}
\label{eq:Wlines}
\end{equation}
where $P_S$ is the singlet probability of a dimer averaged over the chain ($P_S=1$ in the singlet ground state, 0 in the polarized state). By \eqref{eq:Xdimer}, $R_S$ and $R_V$ are $b_1$ times the charge moved onto dot $B$ in the two final states. Each transfer moves $\Delta\langle n_B\rangle\approx0.87$ rather than one electron, owing to the residual double occupancy of the ground state and a small $(1,1)$ admixture in the final state. At the operating point, $\hbar\omega_S=0.578$~meV and $R_S=+0.35a$, while $\hbar\omega_V=0.70$--0.72~meV and $R_V=+0.35$--$0.37a$: both lines move an electron across the same bond.

Equation~\eqref{eq:Wlines} factorizes the response: tunneling, valley phase and spin set the weight, while the charge configuration sets the shift vector. At $\Delta\varphi=0$, it gives $W=3.35\times10^{-3}$ for a singlet chain, equal to the exact dimer value and within 0.2\% of the open two-dimer chain. For $\Delta\varphi\neq0$, the spectral zeros remain exact, while individual line weights deviate from ED by 10--40\% at $t_1/\Delta E_{\rm CT}=0.2$, since second-order intervalley tunneling mixes the valley components of the $(1,1)$ states. The deviation vanishes as $t_1\to0$.

\begin{figure}[t]
\includegraphics[width=\columnwidth]{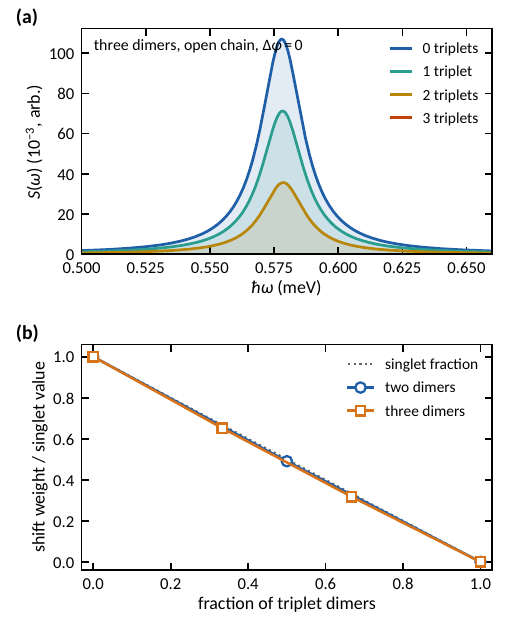}
\caption{Pauli blockade of the shift response. (a) Shift spectra of a three-dimer chain at $\Delta\varphi=0$ and at the operating point marked by the star in Fig.~\ref{fig:charge} ($U=3$~meV, $\Delta E_{\rm CT}=0.5$~meV), in the lowest state with 0--3 triplet dimers. (b) Integrated weight versus triplet fraction, open chains of two and three dimers, with the singlet fraction dotted.}
\label{fig:pauli}
\end{figure}

\begin{figure}[t]
\includegraphics[width=\columnwidth]{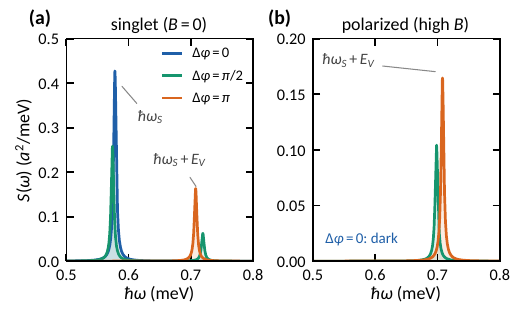}
\caption{Valley phase in the shift spectrum. Open two-dimer silicon chain at the operating point ($U=3$, $U_{12}=0.5$, $t_1=0.1$, $t_2=0.02$, $E_V=0.15$~meV, $\Delta E_{\rm CT}=0.5$~meV) with a uniform valley phase $\Delta\varphi=0$, $\pi/2$ and $\pi$. (a)~Singlet ground state at zero field: the valley-keeping line at $\hbar\omega_S$ weakens and the valley-switching satellite at $\hbar\omega_S+E_V$ grows as $\Delta\varphi$ increases. (b)~Fully polarized state in a high field: the keeping line is Pauli blocked and only the satellite remains, which is dark at $\Delta\varphi=0$.}
\label{fig:valleyspec}
\end{figure}

\begin{figure*}[!t]
\includegraphics[width=0.98\textwidth]{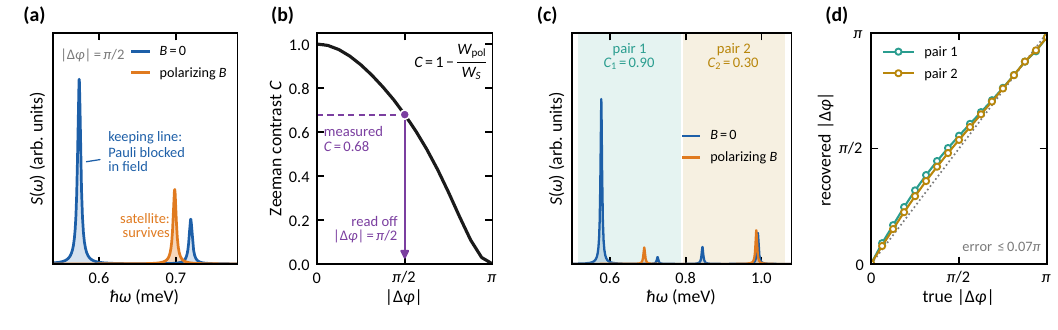}
\caption{Valley-phase readout. Open two-dimer silicon chain ($U=3$, $U_{12}=0.5$, $t_1=0.1$, $t_2=0.02$, $E_V=0.15$~meV) at the operating point $\Delta E_{\rm CT}=0.5$~meV marked by the star in Fig.~\ref{fig:charge}. (a)~Shift spectra of one pair with $|\Delta\varphi|=\pi/2$ at zero field and in a polarizing field: the valley-keeping line is Pauli blocked in the field, while the valley-switching satellite survives. (b)~Zeeman contrast $C=1-W_{\rm pol}/W_S$ against $|\Delta\varphi|$, where the measured $C=0.68$ of (a) reads off $|\Delta\varphi|=\pi/2$. (c)~One spectrum of two pairs with $|\Delta\varphi_1|=\pi/4$ and $|\Delta\varphi_2|=3\pi/4$ and staggered detunings ($\Delta E_{\rm CT}=0.5$ and 0.8~meV), in which each shaded window gives one pair's contrast. (d)~Phase recovered with \eqref{eq:C} against the true phase of each pair, swept from 0 to $\pi$ with the other pair's phase and the interdimer bond phase drawn at random.}
\label{fig:silicon}
\end{figure*}

\subsection{Pauli blockade}
\label{sec:blockade}

Equation~\eqref{eq:Wlines} carries the spin state only through $P_S$. At $\Delta\varphi=0$, only the valley-keeping line exists: each singlet dimer contributes at $\hbar\omega_S$ and each triplet dimer is dark. A Zeeman field drives the chain through sectors of increasing total spin, converting singlet dimers into triplets one at a time. To substantiate rule (ii), Fig.~\ref{fig:pauli}(a) shows the resulting spectra of a three-dimer chain. The single resonance at $\hbar\omega_S\approx0.578$~meV shrinks as dimers turn into triplets and vanishes when all three are triplets. The integrated weight in Fig.~\ref{fig:pauli}(b) falls to 0.65, 0.32 and 0 of its zero-field value for one, two and three triplets (0.49 and 0 for two dimers), 2--5\% below the bare singlet fraction, because the weak interdimer line, which moves charge the other way, gains weight next to triplets (see Appendix~\ref{app:sec:pauli}). The level crossings occur at $g\mu_BB=J$ \eqref{eq:J}, so that the switching field is set by the gate-tunable exchange.

The blockade hence enters only through the singlet probability of each dimer, $P_S=\frac14-\langle\mathbf S_A\cdot\mathbf S_B\rangle$~\cite{Auerbach1994}, which is all that the valley readout of Sec.~\ref{sec:valley} requires. 

\subsection{Valley phase and Zeeman contrast}
\label{sec:valley}

For $\Delta\varphi\neq0$, the second valley opens a path around the blockade, as shown in Fig.~\ref{fig:valleyspec}. At zero field, in the singlet ground state shown in Fig.~\ref{fig:valleyspec}(a), the valley-keeping line at $\hbar\omega_S\approx0.58$~meV dominates, and a valley-switching satellite appears at $\approx\hbar\omega_S+E_V$. Its weight grows as $\sin^2(\Delta\varphi/2)$, and at $\Delta\varphi=\pi$ the keeping amplitude vanishes and only the satellite remains. In a polarizing field, shown in Fig.~\ref{fig:valleyspec}(b), the keeping line is Pauli blocked for every $\Delta\varphi$ and the satellite is the only line, which vanishes at $\Delta\varphi=0$, where intervalley tunneling is zero. Figure~\ref{fig:silicon}(a) overlays the two spectra of one pair with $|\Delta\varphi|=\pi/2$. Equation~\eqref{eq:Wlines} gives the two limits, $W_S=W_\mathrm{keep}|_{P_S=1}+W_\mathrm{switch}$ at zero field and $W_\mathrm{pol}=W_\mathrm{switch}$ at high field. We now define the Zeeman contrast (see Appendix~\ref{app:sec:contrast})
\begin{equation}
C\equiv1-\frac{W_\mathrm{pol}}{W_S}
\simeq\frac{2\rho\cos^2(\Delta\varphi/2)}{2\rho\cos^2(\Delta\varphi/2)+\sin^2(\Delta\varphi/2)},
\label{eq:C}
\end{equation}
with $\rho=(R_S/R_V)(\omega_V/\omega_S)^2\approx(1+E_V/\hbar\omega_S)^2\approx1.6$. Being a ratio of weights measured on the same pair, $C$ is free of instrumental calibration: the drive power reaching the gate, the dipole coupling and the detection gain multiply both weights and cancel, and since the photon frequency rather than a gate voltage is the spectral axis, no lever arm is required.

The collection efficiency, discussed in Sec.~\ref{sec:polcurrent}, cancels as well if it is the same for both lines, which holds when collection is fast compared with relaxation, or when the two excited states, which differ only in valley content and lie 30--35~GHz apart, relax at similar rates. Otherwise, $C$ acquires their ratio. What remains are the line positions, which fix $\rho$ and $E_V$ from the same spectrum, and, for the most accurate inversion, the model parameters $t_1$ and $\Delta E_{\rm CT}$. The readout is thus free of calibration, but not of the model.

The cancellation also assumes that these factors do not change with the field. In dc transport this can fail: a triplet loaded from the leads must relax before it absorbs again, which suppresses the zero-field keeping line once the absorption rate approaches the spin-relaxation rate. The contrast is hence calibration-free at weak drive, where absorption is slow compared with spin relaxation, or with charge sensing of a closed pair, where no leads reset the spin.

The valley readout therefore rests on the relative weights of the two lines and on their positions, through $\rho$ and $E_V$, but not on the shift vectors, which are nearly equal for the two lines. An absorption or dispersive measurement of equal frequency resolution would yield the same $C$. What the shift response adds is the detection: its sign confirms that each pair sits on the $(1,1)$ side of the charge crossover, where \eqref{eq:C} applies, and its zero-bias, background-free signal can be collected for many pairs through one contact or sensor. The switching field $J/g\mu_B\propto\cos^2(\Delta\varphi/2)$ provides an independent check that does not rely on line weights.

The computed contrast in Fig.~\ref{fig:silicon}(b) falls monotonically from 1 at $\Delta\varphi=0$, where $W_\mathrm{pol}=0$, through 0.68 at $\pi/2$ ($W_S=2.51\times10^{-3}$, $W_\mathrm{pol}=0.80\times10^{-3}$), to $\approx0$ at $\pi$. It lies above the single-particle $\cos^2(\Delta\varphi/2)$, since the singlet amplitude carries the $\sqrt2$ of \eqref{eq:ME} and the keeping line has the smaller frequency denominator ($\rho>1$).

Equation~\eqref{eq:C} follows the exact contrast to within 0.08 at every $\Delta\varphi$ (0.95, 0.76 and 0.35 at $\pi/4$, $\pi/2$ and $3\pi/4$, against the exact 0.91, 0.68 and 0.32), whereas $\cos^2(\Delta\varphi/2)$ misses it by up to 0.21. Figure~\ref{fig:silicon}(b) also illustrates the readout: the measured contrast $C=0.68$ of Fig.~\ref{fig:silicon}(a) reads off $|\Delta\varphi|=\pi/2$.

At $\Delta\varphi=\pi$, valley-keeping tunneling vanishes, singlet and triplet reach $(0,2)$ only through the upper valley with equal weight, and the contrast is zero. Both selection-rule zeros survive arbitrary interdimer coupling, and the line-resolved weights remain well defined even where an opposite-sign interdimer line appears (see Appendix~\ref{app:sec:silicon}).

The field dependence of the two lines, in which the switching field $J/g\mu_B$ halves between $\Delta\varphi=0$ and $\pi/2$ as predicted by \eqref{eq:J}, and their temperature dependence are given in Appendix~\ref{app:sec:temp} and Fig.~\ref{fig:fieldsweep}.

Since real devices also have interdot--intervalley coupling~\cite{King2026}, the general statement is rule (iii): the response of the polarized state measures the full intervalley tunneling matrix element, and the splitting of the two lines gives the valley splitting $E_V^B$ of the receiving dot. For random valley phases and dot-to-dot variations of $E_V$, the chain response remains the sum of independent dimer responses to within 3\% for the singlet weight in all eight configurations computed, and for the polarized weight in seven of eight, while variations of $E_V^B$ broaden the satellite but leave the main line in place (see Appendix~\ref{app:sec:random}).

Cementing the role of the contrast as a readout, Figs.~\ref{fig:silicon}(c) and \ref{fig:silicon}(d) apply it to every pair of a chain. In Fig.~\ref{fig:silicon}(c), the two dimers of the chain have different phases, $\Delta\varphi_1=\pi/4$ and $\Delta\varphi_2=3\pi/4$, random interdimer bond phases and staggered detunings, $\Delta E_{\rm CT}=0.5$ and 0.8~meV. One spectrum at zero field and one in a polarizing field then hold a keeping line and a satellite for each pair in its own frequency window, and the integrated weights in the two windows give $C_1=0.90$ and $C_2=0.30$, the contrasts of the isolated dimers. Inverting \eqref{eq:C} in each window, with $\rho=(\omega_V/\omega_S)^2$ taken from the measured line positions, yields $|\Delta\varphi_q|$ without the lever arm, the lead couplings or the optical intensity.

To substantiate this readout, Fig.~\ref{fig:silicon}(d) repeats the procedure while each pair's phase is swept from 0 to $\pi$, with the other pair's phase and the bond phases drawn at random. The extracted phase follows the true one for both pairs, and four realizations differ by less than $0.003\pi$, so that neither the neighboring pair nor the interdimer bonds affect the readout. The remaining error is a systematic overestimate of up to $0.07\pi$ near $|\Delta\varphi|\approx0.3\pi$, inherited from the closed form \eqref{eq:C}. Inverting the exact isolated-dimer contrast instead, which also requires $t_1$ and $\Delta E_{\rm CT}$, reduces it below $0.02\pi$, the residual effect of the chain. Measurement noise sets the remaining limit: an uncertainty of $\pm0.03$ in $C$ gives about $\pm0.02\pi$ near $C\approx0.5$, but grows rapidly below $|\Delta\varphi|\approx0.2\pi$, where $C$ is flat.

\subsection{Drive and detection}
\label{sec:detection}

\subsubsection{Drive}
\label{sec:drive}

The field is applied along the chain axis, through a plunger or barrier gate or an on-chip millimeter-wave line near 140~GHz. Its wavelength of about 2~mm exceeds the array by orders of magnitude, so that the coupling is the dipole term $eE(t)X$, and each transition is driven at the Rabi frequency $\Omega_{n0}=eE_0|X_{n0}|/\hbar$. For a single pair, the continuum assumed by the golden rule is supplied by the width of the line itself, homogeneous, with dephasing time $T_2$, or inhomogeneous, from the spread of pair energies. A resonant pair is then excited at the rate $\Omega_{n0}^2T_2/2\propto|X_{n0}|^2$, and $S(\omega)$ is a generation rate, with $\delta(\hbar\omega-E_{n0})$ standing for the line shape, provided that
\begin{equation}
s=\Omega_{n0}^2T_1T_2\ll1,
\label{eq:sat}
\end{equation}
where $T_1$ is the lifetime of the excited state. Appendix~\ref{app:sec:drive} derives this condition from the Rabi problem, as illustrated in Fig.~\ref{fig:drive}.

For $s\gtrsim1$ the integrated weight of a line grows as $s/\sqrt{1+s}$ rather than as $s$. Lines of different strength then saturate differently and bias the contrast of Sec.~\ref{sec:valley}, which falls from 0.68 to 0.61 at $s=1$ for $|\Delta\varphi|=\pi/2$. Line weights that grow linearly with drive power confirm the weak-drive regime. For $\Omega_{n0}\gg1/T_2$, a pair Rabi-oscillates and \eqref{eq:S} no longer applies, but the Rabi frequency then measures $|X_{n0}|$ directly.

\subsubsection{Polarization and current}
\label{sec:polcurrent}

Measurements differ in which of the two factors of \eqref{eq:S} they record: how often light drives each charge transfer, $|X_{n0}|^2$, or also how far it moves charge, $R_{n0}$. Relaxation does not enter the shift weight itself: once light has transferred an electron, the charge has moved by $R_{n0}$, and relaxation of the final state leaves this displacement in place unless it retraces the excitation~\cite{NagaosaMorimoto2017,IshizukaNagaosa2017,IshizukaNagaosa2021}. This is why shift currents survive disorder and strong localization~\cite{Bajpai2019,IshizukaNagaosa2021}, and why exact eigenstates without a relaxation model suffice to compute $S(\omega)$.

What a measurement records depends on how the excited pair returns to $(1,1)$. On a closed pair, relaxation brings the electron back through the same bond, so that no dc current flows, and a charge sensor records a rectified polarization, the generation rate times the lifetime of the excited state. In a zero-bias dc photocurrent, with dot $A$ coupled to a source and dot $B$ to a drain, the leads carry the displaced charge away before it can return. Each absorbed photon then carries the charge $\Delta\langle n_B\rangle_{n0}=R_{n0}/b_1$ set by the shift vector~\cite{StaffordWingreen1996,IshizukaNagaosa2021}, so that the dc current, recorded as the drive frequency is swept, follows $S(\omega)$ including its sign. The leads alone make the transfer irreversible, and no relaxation within the dots is required.

Absorption and dispersive readout~\cite{BurkardPetta2016,Mi2017} record only $|X_{n0}|^2$: they resolve the two lines of \eqref{eq:twoline}, but not the direction of the transfer. Since the lines of each dimer sit at $\hbar\omega_S\approx\Delta E_{\rm CT}$ and $\hbar\omega_S+E_V^B$, staggered plunger detunings place every dimer at its own frequency, so that one spectrum can address a whole array. These schemes can be analyzed with a Fock-space master-equation description of the dot pair~\cite{MuralidharanDatta2007,Muralidharan2008JPCM,Miller2008,MuralidharanGrifoni2013}, including the role of spin relaxation~\cite{GinzelBurkard2023}.

\subsubsection{Nature of the current}
\label{sec:nature}

For an isolated dimer, this zero-bias photocurrent is the photon-assisted tunneling current of a double dot~\cite{StaffordWingreen1996}. By \eqref{eq:Xdimer}, each absorbed photon drives one tunneling event, and for chains \eqref{eq:Ropen} generalizes the transferred charge to the change of the dipole of the chain.

In a chain contacted at its ends, the current need not be carried by any single electron crossing the device. A charge $e$ displaced by a distance $d$ anywhere between contacts a distance $L$ apart induces the charge $ed/L$ in the external circuit, by the Shockley--Ramo theorem~\cite{Shockley1938,Ramo1939}, so that the dc current is $e/L$ times the net rate at which the chain displaces charge. Each absorbed photon moves charge across one intradimer bond, and transfer to the neighboring dimer passes it on, so that charge advances like a bucket brigade, with each electron moving by about one cell, as in bucket-brigade charge-transfer devices~\cite{SangsterTeer1969} and in the shuttling of single electrons along quantum-dot arrays~\cite{Baart2016,Mills2019}. Unlike shuttling, no clocked gate sequence sets the direction: it is fixed by the sign of $R_{n0}$, that is, by broken inversion, and the transfers add up only because relaxation, or escape into the leads, keeps each of them from being retraced. In the interacting chain considered here, the excited pair is bound to one dimer and passes little charge to its neighbor, so that the current is best collected by contacting each pair, as in the single-dimer geometry above.

The shift current is nonetheless distinct from the two currents more familiar in quantum dots. It is not a transport current: no bias is applied, the energy is supplied by the photon, and the direction is set by the charge configuration through the sign of $R_{n0}$ rather than by a voltage. Nor is it an injection current, which arises from the difference between the velocities of the excited and ground states, is odd under time reversal, and hence vanishes for linearly polarized light unless time reversal is broken~\cite{Sipe2000,Ahn2020}. The shift current is even under time reversal and requires only broken inversion. In the present model, the polarizing field couples only to spin, so that orbital motion retains an effective time-reversal symmetry and no injection current arises. Spin--orbit coupling would add a small contribution odd in $B$.

\section{Discussion}
\label{sec:discussion}

Rules (i)--(iii) are exact for spin-independent tunneling. In silicon, spin--valley coupling mixes the $(0,2)$ singlet and valley-triplet states near $g\mu_BB=E_V$ (1.3~T here)~\cite{Yang2013}, which bounds the high-field regime to $J<g\mu_BB<E_V$. The two-valley description assumes $k_BT\ll E_V\ll\Delta E_{\rm orb}$, where $\Delta E_{\rm orb}$ is the orbital spacing~\cite{Zwanenburg2013,Gamble2013}, with $E_V$ larger than the linewidth. Dots in the low-$E_V$ tail of Si/SiGe devices ($\lesssim20~\mu$eV~\cite{Wuetz2022}) fall outside this regime. Intervalley exchange, valley-dependent charging and pair hopping change the contrast by less than 1\% for couplings up to 1~$\mu$eV, well above their estimated size (see Appendix~\ref{app:sec:Hint}). Finite-size effects are controlled throughout (see Appendices~\ref{app:sec:ring} and \ref{app:sec:valid}).

The operating regime is standard in current gate-defined silicon dot arrays~\cite{Burkard2023,Hensgens2017}. For the parameters used here, the main charge-transfer line lies at 140~GHz, the valley satellite 30--35~GHz above it, the switching fields at 0.18--0.35~T, and $J/k_B$ at 0.24--0.48~K. Since the weight peaks at $\Delta E_{\rm CT}=2t_1$, devices with smaller $t_1$ lower the main line proportionally, while the satellite stays $E_V$ above it.

Relaxation sets the width of each line and the spin populations that the light probes.

Charge dephasing and phonon-assisted relaxation of the $(1,1)$--$(0,2)$ transition broaden every line, and valley relaxation of the $(0,2)\,v_0v_1$ singlet broadens the satellite further, whereas the $(0,2)\,v_0v_1$ triplet cannot relax to $v_0v_0$ without a spin flip. Since the contrast compares weights integrated over the charge-transfer window rather than line heights, broadening leaves $C$ unchanged even if it merges the keeping line and its satellite, as long as the lines of different pairs do not overlap. Resolving the satellite, 30--35~GHz above the keeping line here, additionally separates $W_{\rm keep}$ and $W_{\rm switch}$.

Each optical cycle conserves spin: a dimer excited through either line returns to $(1,1)$ by tunneling in the same spin state. Illumination therefore leaves the thermal spin populations in place, unless spin flips during the short-lived excited state, through spin--orbit or hyperfine coupling or spin--valley mixing near $g\mu_BB=E_V$~\cite{Yang2013}, accumulate faster than spin relaxation restores equilibrium, which weak excitation avoids.

More broadly, the shift vector reports where charge sits and the weight reports which spin states can move it, so that shift currents become a signed, geometric probe of charge, spin and valley, complementary to absorption and to charge sensing. How the weight depends on the spin correlations of longer arrays will be discussed elsewhere. A thermodynamic description of the contacted pair, in which the shift vector sets the coupling between the photon and charge fluxes, will likewise be presented elsewhere.

\section{Conclusion}
\label{sec:conclusion}

We developed a many-body framework that combines Pauli spin--valley blockade with the shift photocurrent, and established that the shift response of a dimerized quantum-dot chain separates into a geometric part and a spin part. By tracing the shift vector across the charge crossover, we made a clear distinction between the direction of the transfer, which is set by the charge configuration and reverses sign at $\Delta E_{\rm CT}=0$, and its weight, which obeys exact spin selection rules and is proportional to the singlet probability of each dot pair. In silicon, the second valley opens a way around the blockade that is controlled by the interdot valley phase: the valley-keeping and valley-switching lines carry weights proportional to $\cos^2(\Delta\varphi/2)$ and $\sin^2(\Delta\varphi/2)$, the Zeeman contrast falls from 1 at $\Delta\varphi=0$ through 0.68 at $\pi/2$ to nearly 0 at $\pi$, and the switching field $J/g\mu_B$ halves between $\Delta\varphi=0$ and $\pi/2$. We also pointed out that, with staggered plunger detunings, one pair of spectra yields the phase of every pair of an array: the closed-form contrast recovers $|\Delta\varphi_q|$ to within $0.07\pi$, and the exact dimer contrast to within $0.02\pi$, independently of the neighboring pairs. The phase is thus read from the relative weights of the two lines, while the sign of the response certifies that each pair is in its $(1,1)$ configuration. The approach developed here can be employed as a spectroscopic tool for the valley phase of quantum-dot arrays.

\begin{acknowledgments}
The authors acknowledge useful discussions with K. S. Burch and G. Burkard. 
The author BM acknowledges funding from the Department of Science and Technology (DST), Government of India, under the National Quantum Mission through Grant No.~DST/QTC/NQM/QMD/2024/4 and the Inani Chair Professorship fund through Grant No.~DO/2024-INAN/001-001. Additionally, the author SM acknowledges the
use of the generative AI models Gemini (Google) and Claude (Opus 5.5) for facilitating discussions and assisting with the numerical analysis and providing structural organization of the manuscript. 
\end{acknowledgments}

\section*{Data availability}
The data and codes that support the findings of this article are available from the authors upon reasonable request.

\appendix
\setcounter{figure}{0}
\renewcommand{\thefigure}{A\arabic{figure}}

\section*{Guide to the appendices}
\begin{figure}[!h]
\includegraphics[width=\columnwidth]{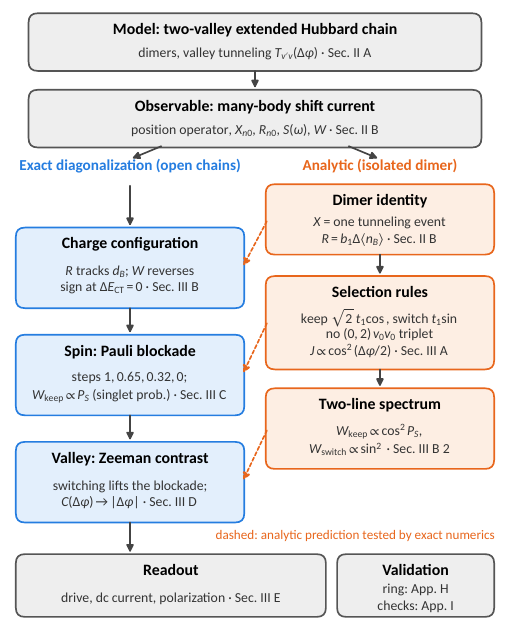}
\caption{Structure of the calculation and guide to the appendices. The model and the many-body shift current \eqref{eq:H}--\eqref{eq:W} are evaluated in two ways: by exact diagonalization of open chains (blue) and analytically for an isolated dimer (orange), where \eqref{eq:Xdimer} reduces every optical transition to one tunneling event. The analytic results, namely the selection rules and exchange \eqref{eq:ME} and \eqref{eq:J} and the two-line weights \eqref{eq:Wlines}, are tested by the exact numerics (dashed arrows): the charge crossover in Fig.~\ref{fig:charge}, the Pauli blockade in Fig.~\ref{fig:pauli}, and the Zeeman contrast \eqref{eq:C} in Fig.~\ref{fig:silicon}.}
\label{fig:flow}
\end{figure}

Figure~\ref{fig:flow} shows how the parts of the calculation fit together: the analytic results for an isolated dimer (orange) and the exact diagonalization of chains (blue) that tests them. The appendices follow the same order. Appendix~\ref{app:grp:shift} also sets out the drive regimes, from Rabi oscillation to the golden rule.

\section{Model}\label{app:grp:model}

\subsection{Hamiltonian, assumptions and charge-transfer gaps}
\label{app:sec:model}
With $U'=U$, the interaction terms of \eqref{eq:H} combine into a valley-independent charging energy, $\sum_vn_{\ell v\uparrow}n_{\ell v\downarrow}+n_{\ell v_0}n_{\ell v_1}=\tfrac12n_{\ell}(n_{\ell}-1)$, and
\begin{equation}
\begin{aligned}
H={}&\sum_{\ell v\sigma}\big(\epsilon_{\ell}+E_V\delta_{v,v_1}\big)n_{\ell v\sigma}+H_{\rm tun}\\
&+U\sum_{\ell}\tfrac12n_{\ell}(n_{\ell}-1)+U_{12}\sum_{q}n_{A_{q}}n_{B_{q}}-g\mu_BBS^z .
\end{aligned}
\label{app:eq:Hfull}
\end{equation}
In a single-orbital dot $\tfrac12n_{\ell}(n_{\ell}-1)=n_{\ell\uparrow}n_{\ell\downarrow}$, whereas in a two-valley dot $n_{\ell\uparrow}n_{\ell\downarrow}$ alone would miss the repulsion between a $v_0$ and a $v_1$ electron, which sets the energy of the $(0,2)\,v_0v_1$ states. Valley physics therefore enters only through $E_V$ and $T_{v'v}$. Within dimer $q$ we split the tunneling into its two directions,
\begin{equation}
\begin{aligned}
H_{A\to B}&=-\sum_\sigma\sum_{v,v'}T_{v'v}\,c^\dagger_{Bv'\sigma}c_{Av\sigma},\\
H_{B\to A}&=H_{A\to B}^\dagger,
\end{aligned}
\label{app:eq:HAB}
\end{equation}
with $t=t_1$, and between dimers the same form holds with $t=t_2$. The spin axis is antiparallel to the field (for $g>0$), so that the lowest triplet is $T_{+1}$. Only $|m|$ enters any result.

The model assumes (a) a barrier smooth enough to conserve the bulk valley index (Appendix~\ref{app:sec:T}), (b) a valley-independent on-site interaction, $U'=U$, without intradot valley exchange or pair hopping (relaxed in Appendix~\ref{app:sec:Hint}), (c) equal valley splittings on both dots (relaxed in Appendix~\ref{app:sec:random}), and (d) valley phases that alternate between the $A$ and $B$ dots (a winding texture is treated in Appendix~\ref{app:sec:texture}).

Without tunneling, a dimer with both electrons in $v_0$ has $E_{(1,1)}=U_{12}$, $E_{(0,2)}=U-2\Delta$ and $E_{(2,0)}=U+2\Delta$, so the downhill and uphill transfers cost
\begin{equation}
\begin{aligned}
\Delta E_{\rm CT}&=U-2\Delta-U_{12},\\
\Delta E'_{\rm CT}&=\Delta E_{\rm CT}+4\Delta,
\end{aligned}
\label{app:eq:gaps}
\end{equation}
0.5 and 4.5~meV at the operating point. With one electron in $v_1$ each gap is raised by $E_V$. The $(1,1)$ configuration is the ground configuration for $U>2\Delta+U_{12}=2.5$~meV.

\subsection{Valley tunneling matrix}
\label{app:sec:T}
In a Si/SiGe or Si-MOS dot, strain and vertical confinement leave the two minima at $\pm k_0\hat z$ lowest, and we write $|{\pm}z\rangle_{\ell}$ for the corresponding states localized in dot $\ell$. Because the barrier is smooth on the scale $\pi/k_0\approx0.3$~nm, tunneling conserves the bulk valley index with equal amplitude for both minima: ${}_B\langle{\pm}z|H_{\rm t}|{\pm}z\rangle_A=t$ and ${}_B\langle{\mp}z|H_{\rm t}|{\pm}z\rangle_A=0$. The interface couples the minima as $H_{V,\ell}=-\frac{E_V}{2}(\cos\varphi_{\ell}\,\tau_x+\sin\varphi_{\ell}\,\tau_y)$, whose eigenstates are $|v\rangle_{\ell}=(|{+}z\rangle_{\ell}+s_v e^{i\varphi_{\ell}}|{-}z\rangle_{\ell})/\sqrt2$ with $s_{v_0}=+1$, $s_{v_1}=-1$ and energies $\mp E_V/2$. Projecting,
\begin{equation}
T_{v'v}={}_B\langle v'|H_{\rm t}|v\rangle_A=\tfrac t2\big(1+s_{v'}s_v\,e^{i\Delta\varphi}\big),
\end{equation}
which is \eqref{eq:T}, or in the basis $(v_0,v_1)$
\begin{equation}
T=t\,e^{i\Delta\varphi/2}\begin{pmatrix}\cos\frac{\Delta\varphi}2&-i\sin\frac{\Delta\varphi}2\\-i\sin\frac{\Delta\varphi}2&\cos\frac{\Delta\varphi}2\end{pmatrix}.
\label{app:eq:Tmat}
\end{equation}
The total weight leaving a valley, $\sum_{v'}|T_{v'v}|^2=t^2$, is independent of $\Delta\varphi$, and $T=t\,\mathbb I$ at $\Delta\varphi=0$ and $t\,\tau_x$ at $\pi$. Only $\Delta\varphi$, defined in a common crystal frame, is gauge invariant, whereas the individual phases, the signs $s_v$ and the common factor $e^{i\Delta\varphi/2}$ are conventions.

\subsection{Valley-phase texture}
\label{app:sec:texture}
A fixed $|\Delta\varphi|$ on every bond admits two profiles: phases that alternate in sign from bond to bond (used in the main text) or that wind with the same sign. They differ because an electron passing between the outer dots of three neighbors can go through either valley of the middle dot, and the two paths interfere with a phase set by the relative sign of the bond phases. On an open chain no loop exists, and the two profiles differ only in the valley phase of the interdimer bonds. Drawing this phase at random changes the recovered valley phase by less than $0.003\pi$, as shown in Sec.~\ref{sec:valley}. On a ring, a winding texture can close a loop with the flux (see Appendix~\ref{app:sec:ring}).

\subsection{\texorpdfstring{Exact reduction at $\Delta\varphi=0$}{Exact reduction at Delta phi = 0}}
\label{app:sec:reduction}
At $\Delta\varphi=0$, $T=t\,\mathbb I$ on every bond, and since all interactions depend only on occupations, the number of upper-valley electrons $N_{v_1}$ commutes with $H$ and $\partial_kH$. For $E_V\gg J$ the ground state and all optically accessible states lie in the $N_{v_1}=0$ block, where $\tfrac12n_{\ell}(n_{\ell}-1)=n_{\ell\uparrow}n_{\ell\downarrow}$ and \eqref{app:eq:Hfull} is the single-orbital chain. For two dimers this block reproduces the full two-valley shift response to $10^{-7}$ for $U\in[0,5]$~meV, except at $U=2.5$~meV ($4\times10^{-3}$, from near-degeneracies), and we use it for three and four dimers at $\Delta\varphi=0$. A pair-hopping term $J_p$ conserves only the parity of $N_{v_1}$, but at $J_p=20~\mu$eV it produces a ground-state $v_1$ occupation of $10^{-4}$ and changes $W$ by $2\times10^{-4}$, while thermal occupation of $N_{v_1}\ge1$ at 50~mK is $\sim e^{-E_V/k_BT}\sim10^{-15}$.

\section{Shift current}\label{app:grp:shift}

\subsection{Golden rule and shift vector}
\label{app:sec:shift}
\emph{Golden rule.} An electron in $E(t)=E_0\cos\omega t$ couples through $H'(t)=eE(t)X$, giving the absorption rate
\begin{equation}
\Gamma_{n0}=\frac{\pi e^2E_0^2}{2\hbar}|X_{n0}|^2\delta(\hbar\omega-E_n+E_0).
\end{equation}
Each transition moves a charge $-e$ by $R_{n0}$, so the dc current, averaged over the drive period, is $j_{\rm dc}=L^{-1}\sum_n(-e)R_{n0}\Gamma_{n0}=-(\pi e^3E_0^2/2\hbar)S(\omega)$ with $S$ of \eqref{eq:S}, where $\omega$ enters only as the drive frequency. At $U=0$ this is the standard shift current~\cite{Sipe2000}. Integrating over $\hbar\omega$ gives \eqref{eq:W}.

\emph{Shift vector.} On an open chain, $X_{n0}=\langle n|X|0\rangle$ and $R_{n0}=\langle n|X|n\rangle-\langle0|X|0\rangle$ \eqref{eq:Ropen}. Final states within $10^{-6}$~meV are grouped into clusters $C$, and with $P_C$ the projector onto a cluster,
\begin{equation}
\sum_{n\in C}|X_{n0}|^2R_{n0}=\langle0|XP_CXP_CX|0\rangle-\langle X\rangle_0\,\langle0|XP_CX|0\rangle,
\end{equation}
which is invariant under rotations within the cluster and reduces to the single-state formula otherwise. Because $X$ conserves spin, a penalty $\lambda[\mathbf S^2-s_0(s_0+1)]^2$ selects the initial multiplet $s_0$ without changing any matrix element, which is needed at $\Delta\varphi=\pi$, where $J=0$ and singlet and triplets of a dimer are degenerate.

\subsection{Dipole element as a tunneling event}
\label{app:sec:Xhop}
For exact eigenstates with $E_0\neq E_n$,
\begin{equation}
\langle n|[X,H]|0\rangle=(E_0-E_n)\langle n|X|0\rangle .
\label{app:eq:comm}
\end{equation}
For one dimer $X=x_An_{\rm tot}+b_1n_B$, and every non-tunneling term of $H$ conserves $n_B$. With $[n_B,c^\dagger_{B\cdot}]=c^\dagger_{B\cdot}$,
\begin{equation}
[X,H]=b_1\big(H_{A\to B}-H_{B\to A}\big)
\label{app:eq:XH}
\end{equation}
exactly, and \eqref{app:eq:comm} gives \eqref{eq:Xdimer}. Coulomb interactions thus enter $X_{n0}$ only through the eigenstates and the denominator, whereas interdot pair or density-assisted hopping would add further terms. With $H(k)=e^{-ikX}He^{ikX}$,
\begin{equation}
\partial_kH=-i[X,H],\qquad
X_{n0}=-i\,\frac{\langle n|\partial_kH|0\rangle}{E_n-E_0},
\label{app:eq:XdkH}
\end{equation}
the form used on the ring (Appendix~\ref{app:sec:ring}). Numerically \eqref{eq:Xdimer} holds to $9\times10^{-13}$ for all non-degenerate pairs of the two-valley dimer with complex $T_{v'v}$.

For an isolated dimer $|n(k)\rangle=e^{-ikX}|n\rangle$, so $\mathcal A_n=b_1\langle n_B\rangle_n$, $X_{n0}$ is $k$ independent, and
\begin{equation}
R_{n0}=b_1\big(\langle n_B\rangle_n-\langle n_B\rangle_0\big).
\label{app:eq:Rnb}
\end{equation}
At $U=0$ the bonding and antibonding orbitals give $R=-b_1\Delta/\sqrt{\Delta^2+t_1^2}=-0.398a$. At the operating point the dominant line lies at 0.5783~meV with $\Delta\langle n_B\rangle=0.873$ and $R=0.3493a$, which the flux-twist calculation reproduces to $2\times10^{-5}a$.

\subsection{Drive regimes: from Rabi oscillation to the golden rule}
\label{app:sec:drive}

A pair driven at detuning $\delta=\omega-\omega_{n0}$ with Rabi frequency $\Omega$ has the excited population
\begin{equation}
P_e(t)=\frac{\Omega^2}{\Omega^2+\delta^2}\,\sin^2\!\Big(\tfrac12\sqrt{\Omega^2+\delta^2}\,t\Big),
\label{eq:rabi}
\end{equation}
which oscillates forever and contains every power of the field. For $\Omega\ll|\delta|$, or $\Omega t\ll1$, it reduces to the first-order result $P_e\simeq(\Omega^2/4)F_t(\delta)$, with $F_t(\delta)=\sin^2(\delta t/2)/(\delta/2)^2$. This function has peak height $t^2$, width $2\pi/t$ and area $2\pi t$, so that $F_t(\delta)\to2\pi t\,\delta(\delta)$ at long times. A single resonant transition hence grows as $(\Omega t/2)^2$, quadratically in time.

\begin{figure*}[!t]
\includegraphics[width=0.9\textwidth]{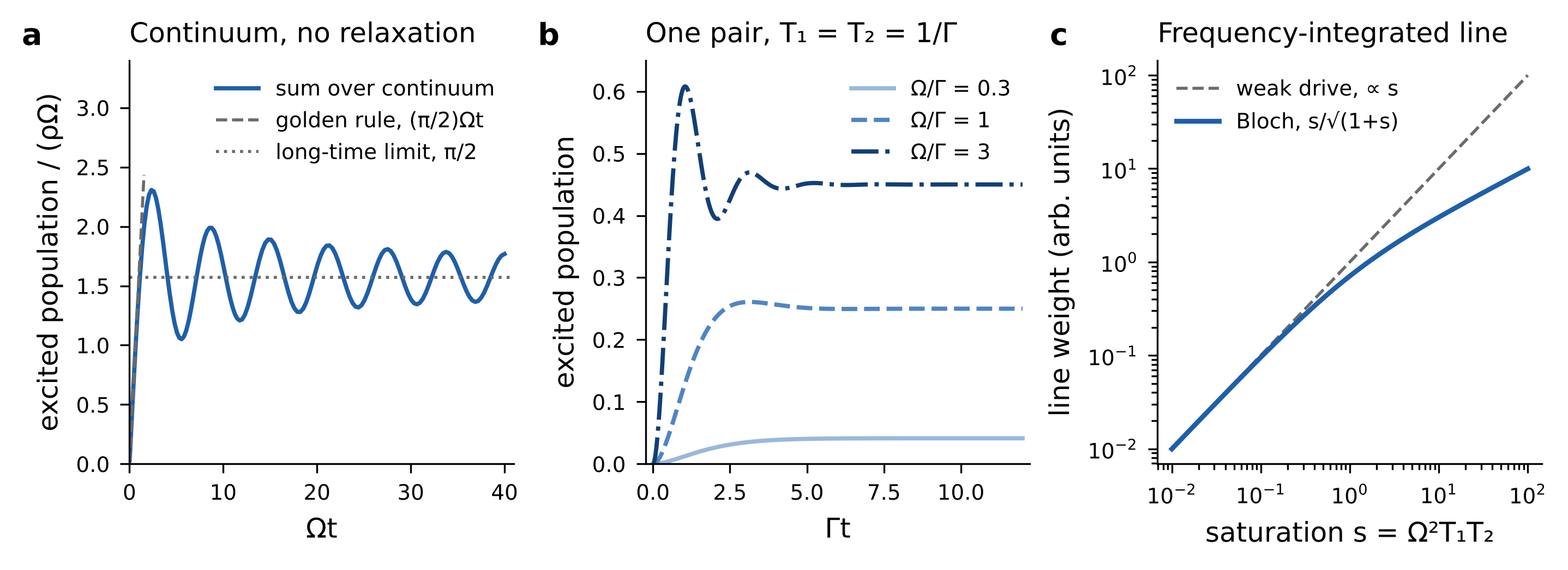}
\caption{Drive regimes. (a) Excited population, in units of $\rho\Omega$, for a flat continuum of two-level transitions without relaxation, against $\Omega t$: golden-rule growth (dashed) up to $\Omega t\approx1$, then ringing about the long-time limit $\pi/2$ (dotted). (b) One resonant pair with $T_1=T_2=1/\Gamma$, from the optical Bloch equations, for $\Omega/\Gamma=0.3$, 1 and 3. (c) Frequency-integrated steady line weight against $s=\Omega^2T_1T_2$: the Bloch result $s/\sqrt{1+s}$ (solid) and its weak-drive limit (dashed). All quantities are dimensionless.}
\label{fig:drive}
\end{figure*}

Summed over a continuum of final states with density $\rho$ per unit energy, the quadratic growth of each state is cut off by the narrowing window $|\delta|\lesssim2\pi/t$, and the total grows linearly at the golden-rule rate $\Gamma=(2\pi/\hbar)|V|^2\rho$, with $V=\hbar\Omega/2$. This holds in the window $\hbar/W\ll t\ll\min(1/\Gamma,1/\Omega)$, with $W$ the range over which $\rho$ and $V$ are smooth. The Rabi oscillation of each final state is still present, but with a different $\delta$ for each, the oscillations dephase in the sum. Figure~\ref{fig:drive}(a) shows the exact sum of \eqref{eq:rabi} over a flat continuum: it follows the golden rule up to $\Omega t\approx1$ and then saturates at $(\pi/2)\rho\Omega$, proportional to $|E_0|$ rather than to $E_0^2$.

A single damped line supplies its own continuum. Dephasing broadens it into a Lorentzian of half-width $1/T_2$, whose peak density, $T_2/\pi$ per unit angular frequency, gives the resonant rate $\Omega^2T_2/2$. The optical Bloch equations give the steady population
\begin{equation}
\rho_{ee}=\frac{\tfrac12 s}{1+s+\delta^2T_2^2},
\label{eq:bloch}
\end{equation}
with $s$ of \eqref{eq:sat}, and its integral over detuning, $(\pi/2T_2)\,s/\sqrt{1+s}$. For $s\ll1$ this is the golden-rule rate times $T_1$, and every line weight is proportional to drive power. For $s\gg1$ the weight grows only as $\sqrt{s}$, as the line saturates and power-broadens, as shown in Fig.~\ref{fig:drive}(b,c). The steady-state theory of Morimoto and Nagaosa~\cite{MorimotoNagaosa2016}, which couples a two-band crystal to a bath at rate $\Gamma$, contains the same factor: their strong-field correction equals $1/\sqrt{1+s}$ for $T_1=T_2=1/\Gamma$, and it turns the shift current from $E_0^2$ into $\Gamma E_0$.

The two lines of the Zeeman contrast saturate with parameters in the ratio of their weights, $W_{\rm pol}/W_S=0.32$ at $|\Delta\varphi|=\pi/2$. With $s$ that of the zero-field line, the contrast becomes $C=1-(W_{\rm pol}/W_S)\sqrt{1+s}/\sqrt{1+sW_{\rm pol}/W_S}$, which gives 0.68 at weak drive, 0.67 at $s=0.1$, 0.61 at $s=1$, 0.48 at $s=10$, and 0.43 in the limit of strong drive. Saturation therefore underestimates the contrast and overestimates $|\Delta\varphi|$, although at $s=0.1$ the error is below 0.01 in $C$.

\section{Two-electron states, selection rules and exchange}\label{app:grp:states}

\subsection{Two-electron states of a dimer}
\label{app:sec:states}
Two electrons on two dots with two valleys and two spins have $\binom82=28$ states. Writing each as space $\otimes$ valley $\otimes$ spin, antisymmetry requires an odd number of antisymmetric factors. In $(0,2)$ the spatial part is symmetric, so the valley--spin part must be antisymmetric, and the $(0,2)$ states with excitation energy below $\Delta E_{\rm CT}+2E_V$ are
\begin{align}
|(0,2)\,v_0v_0,S\rangle&=c^\dagger_{Bv_0\uparrow}c^\dagger_{Bv_0\downarrow}|0\rangle,\\
|(0,2)\,v_0v_1,S\rangle&=\tfrac1{\sqrt2}\big(c^\dagger_{Bv_0\uparrow}c^\dagger_{Bv_1\downarrow}-c^\dagger_{Bv_0\downarrow}c^\dagger_{Bv_1\uparrow}\big)|0\rangle,\\
|(0,2)\,v_0v_1,T_{+1}\rangle&=c^\dagger_{Bv_0\uparrow}c^\dagger_{Bv_1\uparrow}|0\rangle,
\end{align}
plus the $T_0$ and $T_{-1}$ partners of the last. Relative to $(1,1)\,v_0v_0$ they lie at $\Delta E_{\rm CT}$ and $\Delta E_{\rm CT}+E_V$. The $v_1v_1$ singlet lies at $\Delta E_{\rm CT}+2E_V$, and the $(2,0)$ states repeat the ladder from $\Delta E'_{\rm CT}$. No $(0,2)$ triplet exists with both electrons in one valley, since $(c^\dagger_{Bv\sigma})^2=0$, which is the origin of Pauli blockade. Direct intradot valley transitions near $\hbar\omega\approx E_V$, weakly allowed through valley--orbit coupling~\cite{Gamble2013}, conserve spin, are not blockaded, lie far below $\omega_S$ and displace much less charge than $b_1$.

\subsection{\texorpdfstring{Tunneling matrix elements}{Tunneling matrix elements}}
\label{app:sec:ME}
Write $a_\sigma\equiv c^\dagger_{Av_0\sigma}$ and $b_{v\sigma}\equiv c^\dagger_{Bv\sigma}$, so that $|S\rangle=(a_\uparrow b_{0\downarrow}-a_\downarrow b_{0\uparrow})|0\rangle/\sqrt2$ and $|T_{+1}\rangle=a_\uparrow b_{0\uparrow}|0\rangle$. Every $(1,1)$ term has the form $a_\sigma Y|0\rangle$ with $Y$ free of dot-$A$ operators, and
\begin{equation}
H_{A\to B}\,a_\sigma Y|0\rangle=-\sum_{v'}T_{v'0}\,b_{v'\sigma}Y|0\rangle .
\label{app:eq:act}
\end{equation}
For the singlet, the $v'=v_0$ terms give $b_{0\uparrow}b_{0\downarrow}-b_{0\downarrow}b_{0\uparrow}=2b_{0\uparrow}b_{0\downarrow}$: both spin components hop into the same orbital and add coherently. The $v'=v_1$ terms are distinct strings and do not. Hence
\begin{equation}
\begin{aligned}
H_{A\to B}|S\rangle={}&-\sqrt2\,T_{00}\,|(0,2)\,v_0v_0,S\rangle\\
&-T_{10}\,|(0,2)\,v_0v_1,S\rangle .
\end{aligned}
\end{equation}
For the triplet, $b_{0\uparrow}b_{0\uparrow}=0$ blocks valley keeping, and $H_{A\to B}|T_{+1}\rangle=T_{10}|(0,2)\,v_0v_1,T_{+1}\rangle$, and $T_0$ and $T_{-1}$ behave alike. With $|T_{00}|=t|\cos\frac{\Delta\varphi}2|$ and $|T_{10}|=t|\sin\frac{\Delta\varphi}2|$ these are \eqref{eq:ME}. Since $H_{B\to A}$ cannot reach $(0,2)$ from $(1,1)$, \eqref{eq:Xdimer} gives $|X_{n0}|^2\simeq b_1^2|\langle n|H_{A\to B}|0\rangle|^2/(\hbar\omega_{n0})^2$ for $(0,2)$ final states. In the Fock space of one dimer all elements agree with \eqref{eq:ME} to machine precision at $\Delta\varphi=0.3$, 1.1 and 2.5, and the spin-changing and Pauli-forbidden elements vanish identically.

\subsection{Selection rules (i)--(iii)}
\label{app:sec:rules}
Here \emph{(i)} Spin-independent tunneling gives $[\partial_kH,\mathbf S]=0$, so by \eqref{app:eq:XdkH} $X_{n0}=0$ unless $|n\rangle$ and $|0\rangle$ have equal $S$ and $S^z$, for any geometry, interaction or chain length.
\emph{(ii)} With one orbital per dot, $|{\Uparrow}\rangle=\prod_{\ell}c^\dagger_{\ell\uparrow}|0\rangle$ is annihilated by every $c^\dagger_{\ell'\uparrow}c_{\ell\uparrow}$ (Pauli) and by every $c^\dagger_{\ell'\downarrow}c_{\ell\downarrow}$ (no down spins), so $\partial_kH|{\Uparrow}\rangle=0$ and $S(\omega)$ vanishes identically. Numerically, $\|\partial_kH|{\Uparrow}\rangle\|=0$ to machine precision on a two-dimer ring.
\emph{(iii)} With a second valley, $c^\dagger_{\ell'v_1\uparrow}c_{\ell v_0\uparrow}$ moves a spin-up electron into the empty upper valley of an occupied dot, with amplitude $t|\sin\frac{\Delta\varphi}2|$ (or the full intervalley amplitude when interdot--intervalley coupling is present) and an energy cost raised by $E_V$.

\subsection{Valley-dependent exchange}
\label{app:sec:J}
For $t_1\ll\Delta E_{\rm CT}$ and $E_V\gg t_1^2/\Delta E_{\rm CT}$, second-order perturbation theory through the intermediate states of Appendix~\ref{app:sec:states}, with gaps $\Delta E_c\in\{\Delta E_{\rm CT},\Delta E'_{\rm CT}\}$, gives
\begin{equation}
\begin{aligned}
E_S&=E_{11}-\sum_c\left[\frac{2t_1^2\cos^2\frac{\Delta\varphi}2}{\Delta E_c}+\frac{t_1^2\sin^2\frac{\Delta\varphi}2}{\Delta E_c+E_V}\right],\\
E_T&=E_{11}-\sum_c\frac{t_1^2\sin^2\frac{\Delta\varphi}2}{\Delta E_c+E_V}.
\end{aligned}
\end{equation}
The valley-switching terms cancel in the difference because the $v_0v_1$ singlet and triplet are degenerate, leaving
\begin{equation}
J=E_T-E_S\simeq2t_1^2\cos^2\frac{\Delta\varphi}{2}\left[\frac{1}{\Delta E_{\rm CT}}+\frac{1}{\Delta E'_{\rm CT}}\right],
\label{app:eq:Jvalley}
\end{equation}
which is \eqref{eq:J} and reduces to $4t_1^2/U$ for $\Delta=U_{12}=0$. Table~\ref{app:tab:Jacc} compares its magnitude with exact diagonalization. The $\Delta\varphi$ dependence is more accurate than the magnitude: the exact $J(\Delta\varphi)/J(0)$ is 0.854, 0.509, 0.155 and 0 at $\Delta\varphi/\pi=0.25$, 0.5, 0.75 and 1, against $\cos^2(\Delta\varphi/2)=0.854$, 0.500, 0.146 and 0 (0.508 at $\pi/2$ for the two-dimer chain, and 0.521 for $E_V^A=0.10$, $E_V^B=0.20$~meV). At $\pi/2$, $J/t_1^2$ converges to the leading-order 2.222 as $t_1\to0$ (2.104, 2.199, 2.217, 2.221 for $t_1=0.1$, 0.05, 0.025, 0.0125~meV). The two-dimer chain gives $J=0.0408$--0.0410~meV, close to the dimer value 0.0414~meV. An intradot Hund exchange $J_H$ splits the $v_0v_1$ manifold and spoils the cancellation, leaving a small negative $J(\pi)$, while the selection rules are unaffected.

\begin{table}[t]
\caption{Exchange of one dimer at $\Delta\varphi=0$: exact diagonalization against \eqref{app:eq:Jvalley} (energies in meV).}
\label{app:tab:Jacc}
\footnotesize
\begin{ruledtabular}
\begin{tabular}{ccccc}
$U$ & $\Delta E_{\rm CT}$ & $J$ exact & $J$, \eqref{app:eq:Jvalley} & ratio\\\hline
3.0 & 0.5 & 0.04135 & 0.04444 & 0.930\\
3.5 & 1.0 & 0.02352 & 0.02400 & 0.980\\
4.0 & 1.5 & 0.01681 & 0.01697 & 0.991\\
6.0 & 3.5 & 0.00836 & 0.00838 & 0.998\\
\end{tabular}
\end{ruledtabular}
\end{table}

\subsection{General on-site interaction}
\label{app:sec:Hint}
For one orbital envelope and two valleys the general on-site interaction has four constants,
\begin{equation}
\begin{aligned}
H_{\rm int}={}&U\sum_vn_{v\uparrow}n_{v\downarrow}+U'n_{v_0}n_{v_1}\\
&-J_v\big(2\,\mathbf S_{v_0}\!\cdot\mathbf S_{v_1}+\tfrac12n_{v_0}n_{v_1}\big)\\
&+J_p\big(c^\dagger_{v_0\uparrow}c^\dagger_{v_0\downarrow}c_{v_1\downarrow}c_{v_1\uparrow}+\mathrm{h.c.}\big),
\end{aligned}
\label{app:eq:Hint}
\end{equation}
and \eqref{app:eq:Hfull} is the case $U'=U$, $J_v=J_p=0$. Because the two valleys share one envelope, $U-U'$, $J_v$ and $J_p$ come only from the $2k_0$ Fourier component of the Coulomb interaction and are about $0.035~\mu$eV in a 10~nm dot with a flat interface~\cite{Jiang2013,Culcer2010}. In $(0,2)$, $J_v$ lowers the $v_0v_1$ triplet by $2J_v$, $U'$ shifts both $v_0v_1$ states, and $J_p$ mixes the $v_0v_0$ and $v_1v_1$ singlets. We include these terms for one dimer, either all three with a common strength $J$ in the rotationally invariant (Kanamori) form, $J_v=J_p=J$ and $U'=U-2J$, or one at a time, using an independent code in the $(|{+}z\rangle,|{-}z\rangle)$ basis that reproduces \eqref{app:eq:Hfull} to $10^{-14}$ when they vanish. At $\Delta\varphi=0$ the polarized triplet stays exactly dark for every term, so the Pauli rule is unaffected, and $J$, $\hbar\omega_S$ and $R_S$ change by at most $2\times10^{-4}$ for strengths up to $20~\mu$eV. At $\Delta\varphi=\pi/2$, $J_v$ lowers the $(0,2)\,v_0v_1$ triplet and $U'<U$ shifts the satellite, so that the contrast decreases: from 0.675 by 0.3\% at $1~\mu$eV, 2\% at $5~\mu$eV, 8\% at $20~\mu$eV and 22\% at $50~\mu$eV for the common strength. Pair hopping alone leaves the contrast unchanged to 0.3\%. Since the realistic strength is about $0.035~\mu$eV, these terms are negligible for the readout.

\section{Charge crossover and finite-size effects}\label{app:grp:cross}

\subsection{Crossover and operating window}
\label{app:sec:cross}
At $\Delta\varphi=0$ the weight reverses sign between $U=2.50$ and $2.51$~meV, $d_B$ crosses $\frac12$ at $U\approx2.5$~meV, and the shift vector of the dominant line vanishes ($-0.003a$, $-0.005a$ and $-0.005a$ for two, three and four dimers) at the minimum of the optical gap ($\approx0.28$~meV). Across the window $\Delta E_{\rm CT}=0.25$--1~meV, $d_B$ falls from 0.17 to 0.02, the line moves from 0.38 to 1.04~meV, and $W$ drops from $6.0\times10^{-3}$ to $1.1\times10^{-3}$. The valley phase moves neither: in the two-valley two-dimer chain at $\Delta\varphi=\pi/2$ the sign change lies between $U=2.5$ and 2.6~meV, $d_B$ crosses $\frac12$ at $U\approx2.5$~meV, and at the operating point $d_B=0.049$ and $R=+0.34a$.

\section{Two-line spectrum}
\label{app:sec:lines}
\emph{Derivation.} For $t_2\ll\Delta E_{\rm CT}$ the dimers absorb independently and $1/L$ becomes $1/a$ per dimer. Starting from a $(1,1)$ dimer in $|\psi\rangle=\alpha|S\rangle+\sum_m\beta_m|T_m\rangle$, Appendix~\ref{app:sec:ME} gives
\begin{equation}
\begin{aligned}
|\langle(0,2)\,v_0v_0,S|H_{A\to B}|\psi\rangle|^2&=2t_1^2\cos^2\tfrac{\Delta\varphi}2\,|\alpha|^2,\\
\sum_{f\in(0,2)\,v_0v_1}|\langle f|H_{A\to B}|\psi\rangle|^2&=t_1^2\sin^2\tfrac{\Delta\varphi}2,
\end{aligned}
\label{app:eq:ME2lines}
\end{equation}
the second independent of the spin state. With $P_S=|\alpha|^2$, multiplying by $b_1^2R/(\hbar\omega)^2$ and $1/a$ gives \eqref{eq:twoline} and \eqref{eq:Wlines}. We keep the exact transition energies in the denominators, whereas the bare gaps would give $W_{\rm keep}=4.49\times10^{-3}$ instead of $3.35\times10^{-3}$ at $\Delta\varphi=0$.

\emph{Shift vectors.} For pure $(1,1)$ and $(0,2)$ states $R_S=R_V=b_1=0.4a$. In the exact states the ground state has $\langle n_B\rangle_0=1.063$ ($d_B=0.064$) and the final state a $(1,1)$ admixture of $\approx2(t_1/\Delta E_{\rm CT})^2=0.064$, so $\Delta\langle n_B\rangle=0.87$ (Table~\ref{app:tab:RSRV}). In the chain the main line lies at 0.577--0.579~meV with $R=+0.34$--$0.35a$. The $(2,0)$ line moves charge the other way but carries only $(\hbar\omega_S/\Delta E'_{\rm CT})^2|R'|/R_S\approx2\%$ of the main weight.

\begin{table}[t]
\caption{Shift vectors of the charge-transfer lines of one dimer at $U=3$~meV.}
\label{app:tab:RSRV}
\footnotesize
\begin{ruledtabular}
\begin{tabular}{lccc}
line & $\hbar\omega$ (meV) & $\Delta\langle n_B\rangle$ & $R$ ($a$)\\\hline
keeping, $\Delta\varphi=0$ & 0.578 & 0.873 & $+0.349$\\
switching, $S$, $\Delta\varphi=\pi/2$ & 0.719 & 0.881 & $+0.353$\\
switching, $T_{+1}$, $\Delta\varphi=\pi/2$ & 0.698 & 0.914 & $+0.366$\\
switching, $\Delta\varphi=\pi$ & 0.708 & 0.898 & $+0.359$\\
$(2,0)$ line, $\Delta\varphi=0$ & 4.55 & $-1.06$ & $-0.425$\\
\end{tabular}
\end{ruledtabular}
\end{table}

\emph{Exact lines and accuracy.} Table~\ref{app:tab:rules} lists the exact lines of one dimer. Every forbidden path of Fig.~\ref{fig:transitions} is absent: Pauli-blocked transitions because the final state does not exist, spin-forbidden ones to $|X|^2<10^{-13}a^2$. At $\Delta\varphi=0$, $2b_1^2t_1^2/(\hbar\omega_S)^2=9.58\times10^{-3}a^2$ equals the exact value, and with $R_S=0.349a$ \eqref{eq:Wlines} gives $W=3.35\times10^{-3}$, against $3.34\times10^{-3}$ for the two-dimer chain. For $\Delta\varphi\neq0$ the zeros remain exact, but second-order intervalley tunneling, of relative size $t_1^2/(\Delta E_{\rm CT}E_V)=0.13$, mixes the valley components of the $(1,1)$ states and changes individual weights by 10--40\% (up to 60\% for the weak triplet line at $\pi/4$, as listed in Table~\ref{app:tab:ratio}). These corrections vanish as $t_1\to0$: at $\pi/2$ the three ratios are 1.21, 0.90, 1.36 at $t_1=0.1$~meV, 1.06, 0.98, 1.08 at 0.05~meV, and 1.015, 0.994, 1.020 at 0.025~meV. An isolated dimer already reproduces the chain results of Sec.~\ref{sec:valley}: contrasts of 1.00, 0.68 and 0.00 at $\Delta\varphi=0$, $\pi/2$, $\pi$, switching fields of 0.36 and 0.18~T, and the polarized satellite 0.12~meV above $\omega_S$.

\begin{table*}[t]
\caption{Charge-transfer lines of one dimer at the parameters of the main text ($t=0.1$~meV, $t_2=0$), with shift weight $W=|X_{n0}|^2R_{n0}$.}
\label{app:tab:rules}
\begin{ruledtabular}
\begin{tabular}{llcccc}
$\Delta\varphi$ & transition & $\hbar\omega$ (meV) & $|X_{n0}|^2$ ($a^2$) & $R_{n0}$ ($a$) & $W$ ($a^3$)\\
\hline
0 & $S\to(0,2)\,v_0v_0\,S$ & 0.578 & $9.58\times10^{-3}$ & $+0.349$ & $3.35\times10^{-3}$\\
 & $T_{+1}\to$ any & -- & 0 & -- & 0\\
$\pi/2$ & $S\to(0,2)\,v_0v_0\,S$ & 0.574 & $5.86\times10^{-3}$ & $+0.346$ & $2.03\times10^{-3}$\\
 & $S\to(0,2)\,v_0v_1\,S$ & 0.719 & $1.39\times10^{-3}$ & $+0.353$ & $4.91\times10^{-4}$\\
 & $T_{+1}\to(0,2)\,v_0v_1\,T_{+1}$ & 0.698 & $2.24\times10^{-3}$ & $+0.366$ & $8.17\times10^{-4}$\\
$\pi$ & $S\to(0,2)\,v_0v_1\,S$ & 0.708 & $3.60\times10^{-3}$ & $+0.359$ & $1.29\times10^{-3}$\\
 & $T_{+1}\to(0,2)\,v_0v_1\,T_{+1}$ & 0.708 & $3.60\times10^{-3}$ & $+0.359$ & $1.29\times10^{-3}$\\
\end{tabular}
\end{ruledtabular}
\end{table*}

\begin{table}[t]
\caption{Ratio of the exact $|X_{n0}|^2$ of one dimer to its leading-order value ($t_1=0.1$~meV).}
\label{app:tab:ratio}
\footnotesize
\begin{ruledtabular}
\begin{tabular}{lccc}
$\Delta\varphi$ & keeping, $S$ & switching, $S$ & switching, $T$\\\hline
$\pi/4$ & 1.05 & 0.80 & 1.63\\
$\pi/2$ & 1.21 & 0.90 & 1.36\\
$3\pi/4$ & 1.44 & 1.04 & 1.18\\
$\pi$ & -- & 1.13 & 1.13\\
\end{tabular}
\end{ruledtabular}
\end{table}

\section{Blockade of the chain}
\label{app:sec:pauli}
At $\Delta\varphi=0$ and the operating point, the weight normalized to the all-singlet value is 1, 0.652, 0.318 and 0 for $m=0$--3 triplet dimers of a three-dimer chain, 1, 0.733, 0.483, 0.231 and 0 for four dimers, and 1, 0.491 and 0 for two dimers with two valleys, with level crossings at $g\mu_BB=0.0410$--0.0421~meV. The excess suppression over the singlet fraction (2--5\% for three dimers) does not come from the valley-keeping line, whose weight per singlet dimer and shift vector stay constant to 0.2\% and $0.001a$. It comes from the weak interdimer line near 1.05~meV (see Appendix~\ref{app:sec:silicon}), which moves charge the other way and gains weight when a neighboring dimer is polarized.

\section{Valley phase in the chain}\label{app:grp:valley}

\subsection{Zeeman contrast}
\label{app:sec:contrast}
With $W_S=W_{\rm keep}|_{P_S=1}+W_{\rm switch}$ and $W_{\rm pol}=W_{\rm switch}$,
\begin{equation}
\begin{aligned}
C&=\frac{W_{\rm keep}|_{P_S=1}}{W_{\rm keep}|_{P_S=1}+W_{\rm switch}},\\
\frac{W_{\rm keep}|_{P_S=1}}{W_{\rm switch}}&=\frac{2\rho\cos^2(\Delta\varphi/2)}{\sin^2(\Delta\varphi/2)},
\end{aligned}
\end{equation}
which gives \eqref{eq:C}, with $\rho\approx(1+E_V/\hbar\omega_S)^2=1.59$. Writing $c^2=\cos^2\frac{\Delta\varphi}2$ and $s^2=\sin^2\frac{\Delta\varphi}2$,
\begin{equation}
C-c^2=\frac{c^2s^2\,(2\rho-1)}{2\rho c^2+s^2}>0\qquad\text{for }\rho>\tfrac12 ,
\end{equation}
so $C$ exceeds $\cos^2(\Delta\varphi/2)$: the factor 2 is the square of the singlet $\sqrt2$, and $\rho>1$ reflects the $\omega^{-2}$ in $|X_{n0}|^2$. Table~\ref{app:tab:contrast} gives the computed values. The weights are integrated over the charge-transfer window, $0.3$--$1.2$~meV, on the open two-dimer chain. At $\Delta\varphi=\pi$, $J=0$ and the two lowest $S=0$ states of the chain are 3~neV apart, far below $k_BT=4.3~\mu$eV, and their average gives $C=-0.0003$.

\begin{table}[t]
\caption{Zeeman contrast of the open two-dimer chain: computed weights (in $10^{-3}$), \eqref{eq:C}, and $\cos^2(\Delta\varphi/2)$.}
\label{app:tab:contrast}
\footnotesize
\begin{ruledtabular}
\begin{tabular}{cccccc}
$\Delta\varphi$ & $W_S$ & $W_{\rm pol}$ & $C$ & \eqref{eq:C} & $\cos^2\frac{\Delta\varphi}2$\\\hline
0 & 3.34 & 0 & 1.000 & 1.000 & 1.000\\
$\pi/4$ & 3.12 & 0.29 & 0.906 & 0.949 & 0.854\\
$3\pi/8$ & 2.86 & 0.56 & 0.806 & 0.877 & 0.691\\
$\pi/2$ & 2.51 & 0.80 & 0.680 & 0.760 & 0.500\\
$5\pi/8$ & 2.10 & 1.01 & 0.522 & 0.586 & 0.309\\
$3\pi/4$ & 1.70 & 1.15 & 0.324 & 0.352 & 0.146\\
$7\pi/8$ & 1.39 & 1.24 & 0.108 & 0.112 & 0.038\\
$\pi$ & 1.27 & 1.27 & 0.000 & 0 & 0\\
\end{tabular}
\end{ruledtabular}
\end{table}

\subsection{Interdimer line and dependence on \texorpdfstring{$t_2$}{t2}}
\label{app:sec:silicon}
Finite $t_2$ adds a weak interdimer charge-transfer line at 1.05--1.19~meV with shift vector $\approx-0.63a$, set by the separation of neighboring dimers. It obeys the same valley-controlled blockade. Table~\ref{app:tab:t2} shows four values of $t_2$ on the open two-dimer chain. Both selection-rule zeros hold for any $t_2$: the keeping line of the polarized state vanishes to numerical precision. The contrast at $\pi/2$ rises from 0.68 to 0.82 at $t_2=t_1$, since the opposite-sign interdimer line reduces the integrated singlet weight, but the line-resolved weights stay well defined. The weight is nearly independent of $t_2$ up to 0.05~meV and finite as $t_2\to0$: it probes local charge displacement, not long-range transport.

\begin{table*}[t]
\caption{Open two-dimer silicon chain, $t_1=0.1$~meV. Weights integrated over the charge-transfer window, $W_S$ (singlet) and $W_P$ (polarized), and line-resolved weights.}
\label{app:tab:t2}
\begin{ruledtabular}
\begin{tabular}{lcccc}
$t_2$ (meV) & 0.002 & 0.02 & 0.05 & 0.1\\\hline
$W_S$ ($10^{-3}$), $\Delta\varphi=0$ & 3.35 & 3.34 & 3.32 & 3.09\\
$1-W_P/W_S$, $\Delta\varphi=0$ & 1.000 & 1.000 & 1.000 & 1.000\\
$1-W_P/W_S$, $\Delta\varphi=\pi/2$ & 0.675 & 0.680 & 0.703 & 0.820\\
keeping line, polarized/singlet & $<10^{-28}$ & $<10^{-28}$ & $<10^{-28}$ & $<10^{-28}$\\
valley line, polarized, $\pi/2$ ($10^{-4}$) & 8.2 & 8.2 & 8.4 & 9.1\\
interdimer line, singlet, $\pi/2$ ($10^{-3}$) & $-0.0002$ & $-0.016$ & $-0.10$ & $-0.29$\\
\end{tabular}
\end{ruledtabular}
\end{table*}

\subsection{Temperature}
\label{app:sec:temp}
Thermal averages, computed on the open two-dimer chain, include all spin multiplets with their Zeeman sublevels and the valley-excited states within 0.45~meV of the ground state. At zero field the keeping line keeps its weight for $k_BT\lesssim0.2J$, with $J=0.041$ and 0.021~meV ($J/k_B=0.48$ and 0.24~K) at $\Delta\varphi=0$ and $\pi/2$: at 50~mK it retains 100\% and 98\% of its zero-temperature weight. It then decays on the scale $k_BT\sim J$, to 69\% and 47\% at 0.25~K and to 48\% and 38\% at 0.5~K, as thermally populated triplets are Pauli blocked. At $\pi/2$ the satellite, through which the triplets transfer, grows by 35\% at 0.25~K. Above about 1~K, states outside the window change the weights by a few percent.

\begin{figure}[!h]
\includegraphics[width=0.62\columnwidth]{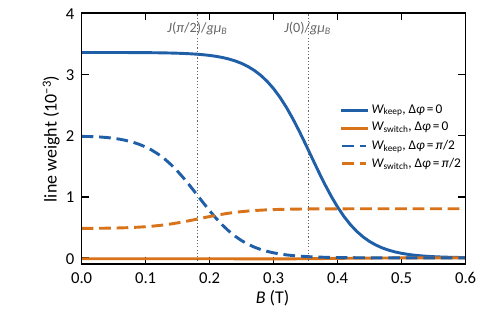}
\caption{Weights of the valley-keeping line at $\omega_S$ and the valley-switching line at $\omega_S+E_V$, $W_{\rm keep}$ and $W_{\rm switch}$ of \eqref{eq:Wlines}, against field at 50~mK for the open two-dimer silicon chain, thermally averaged over all spin multiplets and valley-excited states. Vertical lines mark $J/g\mu_B$.}
\label{fig:fieldsweep}
\end{figure}

Figure~\ref{fig:fieldsweep} follows the two line weights through the singlet--triplet crossing at 50~mK. For $\Delta\varphi=\pi/2$ the keeping weight falls and the switching weight rises near $J/g\mu_B=0.18$~T, whereas for $\Delta\varphi=0$ the switching weight stays zero and the keeping weight falls to zero across $J/g\mu_B=0.35$~T. The switching field therefore halves between $\Delta\varphi=0$ and $\pi/2$, and thermal population of the nearby triplet broadens the transition over $k_BT/g\mu_B\approx0.04$~T. At zero field the singlet weight decays on the scale $k_BT\sim J$, which gives an all-optical measure of $J$.

\subsection{Random valley phases and unequal valley splittings}
\label{app:sec:random}
For eight realizations of the open two-dimer chain with $\varphi$ uniform in $[0,2\pi)$ and $E_V$ uniform in $[0.10,0.20]$~meV on every dot, the singlet weight equals the sum of independent dimers to within 2.5\% in all cases, and the polarized weight to within 2.5\% in seven and 7\% in the eighth, in which one pair has $|\Delta\varphi|\approx0.1\pi$ and hence a weak satellite. The satellite of a dimer sits at $\omega_S+E_V^B$, set by the receiving dot: 0.195~meV above the singlet line for $E_V^A=0.10$, $E_V^B=0.20$~meV, 0.096~meV for the reverse, and 0.145~meV for equal splittings, while the singlet line moves by at most $4~\mu$eV. Variations of $E_V^{B_{q}}$ along a chain therefore broaden the satellite but not the main line.

Each pair can be read out separately once its lines are separated in frequency. We give the two dimers of the open chain different phases, $\Delta\varphi_1=\pi/4$ and $\Delta\varphi_2=3\pi/4$, and draw the phase of the interdimer bond at random (three realizations). With equal detunings the lines of the two pairs coincide and the chain yields a single contrast, $C=0.702$--$0.705$. This is the weight-averaged contrast of the two pairs ($0.696$ from the summed weights of isolated dimers), not the contrast of either, so the two phases cannot be told apart. Lowering the detuning of the second pair to $\Delta=0.85$~meV moves its lines up by $0.27$~meV. Integrating each pair's keeping line and satellite separately then gives $C_1=0.9045$--$0.9056$ and $C_2=0.297$--$0.300$, against $0.9045$ and $0.298$ for the isolated dimers, which corresponds to errors below $0.005$~rad in either phase. Figures~\ref{fig:silicon}(c) and \ref{fig:silicon}(d) show this configuration and the continuous sweep of each pair's phase.

\section{Ring geometry and the flux twist}
\label{app:sec:ring}
\begin{figure}[!h]
\centering
\includegraphics[width=0.5\columnwidth]{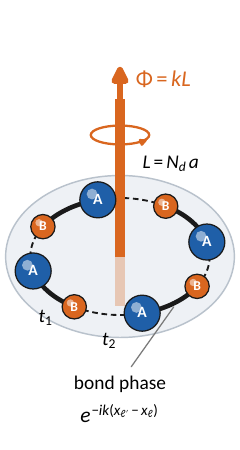}
\caption{Ring of $N_d$ dimers threaded by a fictitious flux $\Phi=kL$, $L=N_da$. A hop from dot $\ell$ to dot $\ell'$ acquires the bond phase $e^{-ik(x_{\ell'}-x_\ell)}$.}
\label{fig:ring}
\end{figure}

All results of the main text are computed on open chains. Here we show that the many-body formulation of Resta~\cite{Resta1998,Resta2024}, which treats a ring, gives the same results. On a ring of length $L$, $x$ and $x+L$ denote the same point, so that $X$ is not a legitimate operator. Only its exponential with a single winding, $e^{i2\pi X/L}$, is single valued, and the polarization is the phase of its ground-state expectation value. To obtain transition dipoles and excited-state shift vectors as well, a fictitious flux $\Phi=kL$ threads the ring, as sketched in Fig.~\ref{fig:ring}. The transition dipole then follows from the current operator $\partial_kH$ \eqref{app:eq:XdkH}, and the shift vector is \eqref{eq:Rintro} averaged over twists,
\begin{equation}
X_{n0}=\frac{-i\langle n|\partial_kH|0\rangle}{E_n-E_0},\qquad R_{n0}=\overline{\partial_k\phi_{n0}+\mathcal A_n-\mathcal A_0},
\label{eq:Rring}
\end{equation}
with $\phi_{n0}=-\arg X_{n0}$ and $\mathcal A_n=i\langle n|\partial_kn\rangle$. The flux is a device that defines position on a loop, and it is neither a physical field nor a circulating current. On an open chain the twist encloses no flux, $H(k)=e^{-ikX}He^{ikX}$ holds exactly, the spectrum does not depend on $k$, and \eqref{eq:Rring} reduces identically to \eqref{eq:Ropen}.

\emph{Twist.} A flux $kL$ threads the ring ($L=N_da$), and a hop from $\ell$ to $\ell'$ acquires $e^{-ik(x_{\ell'}-x_{\ell})}$ with $x_{\ell'}-x_{\ell}$ the minimal-image bond length. In this true-length gauge $\partial_kH$ is the uniform-field current operator and the Berry connection measures the center of charge. Locally, it coincides with $e^{-ikX}He^{ikX}$, and globally with Resta's twist $e^{i2\pi X/L}$~\cite{Resta1998}. Placing the whole twist on one boundary bond leaves the spectrum unchanged to $10^{-14}$ but gives a wrong-sign, suppressed response ($-3.3\times10^{-4}$ instead of $+3.34\times10^{-3}$ at $t_2=0.02$~meV).

\emph{Shift vector.} With $X_{n0}=|X_{n0}|e^{-i\phi_{n0}}$ and $\mathcal A_n=i\langle n|\partial_kn\rangle$, $R_{n0}=\partial_k\phi_{n0}+\mathcal A_n-\mathcal A_0$~\cite{Resta2024}, which is gauge invariant. In discrete form,
\begin{equation}
\begin{aligned}
R_{n0}\,dk=-\arg\big[&X_{n0}(k{+}dk)\,X_{0n}(k)\\
&\times\langle n(k)|n(k{+}dk)\rangle\,\langle0(k{+}dk)|0(k)\rangle\big],
\end{aligned}
\end{equation}
evaluated with $dk=10^{-5}$ and averaged over twists.

\emph{Degenerate manifolds.} Final states within $10^{-4}$--$10^{-3}$~meV are grouped into clusters $C$ and degenerate initial states into manifolds $D$. Each subspace is parallel-transported with the unitary part $W$ of its overlap matrix, and
\begin{equation}
\begin{aligned}
&\sum_{n\in C,\,d\in D}|X_{nd}|^2R_{nd}\\
&\quad=-\frac1{dk}\,\mathrm{Im}\,\mathrm{Tr}\big[X^\dagger_{CD}(k)\,W_CX_{CD}(k{+}dk)W_D^\dagger\big],
\end{aligned}
\end{equation}
which is invariant under rotations within each subspace and reduces to the single-state formula otherwise.

\emph{Ring versus open chain.} The ring represents a long chain with few dimers, in which every dimer has two neighbors and none sits at an end. Since each charge transfer at the operating point is confined to one dimer, the two boundary conditions differ only at second order in $t_2/\Delta E_{\rm CT}$. To separate the boundary condition from the chain length, Table~\ref{app:tab:ringopen} compares a ring and an open chain of the same length, for two, three and four dimers in the single-orbital model at $\Delta\varphi=0$. In the $(1,1)$ regime the two agree to 0.15--0.3\% at the operating point and to about 1\% at $U=4$~meV, with line positions within 0.01~meV and shift vectors within $0.01a$. In the band insulator the open chain exceeds the ring by 4--7\%, a difference that grows with the number of dimers since neither geometry has converged there. At the crossover the weight nearly vanishes, and the two differ by at most $0.04\times10^{-3}$, about 1\% of the weight at the operating point, except for the two-dimer ring, whose winding term produces the spurious peak described above. The four-dimer rings in this comparison use four twists, and finer twist averages change their weight by about 1\%.

\begin{table}[!h]
\caption{Ring versus open chain of the same length: shift weight $W$ ($10^{-3}$, per unit length) over the charge-transfer window, single-orbital model at $\Delta\varphi=0$, in the band insulator ($U=1$~meV), at the crossover (2.5~meV), at the operating point (3~meV) and deep in $(1,1)$ (4~meV). Last column: relative difference, or absolute difference at the crossover. The two-dimer ring is omitted at the crossover, where its winding term fails.}
\label{app:tab:ringopen}
\footnotesize
\begin{ruledtabular}
\begin{tabular}{lcrrr}
$U$ (meV) & $N_d$ & ring & open & diff.\\\hline
1.0 & 2 & $-0.508$ & $-0.528$ & 3.9\%\\
 & 3 & $-0.475$ & $-0.499$ & 5.1\%\\
 & 4 & $-0.441$ & $-0.473$ & 7.2\%\\
2.5 & 2 & --- & $-0.125$ & ---\\
 & 3 & $-0.158$ & $-0.129$ & $0.03$\\
 & 4 & $-0.186$ & $-0.145$ & $0.04$\\
3.0 & 2 & $+3.334$ & $+3.344$ & 0.3\%\\
 & 3 & $+3.326$ & $+3.331$ & 0.15\%\\
 & 4 & $+3.306$ & $+3.316$ & 0.3\%\\
4.0 & 2 & $+0.529$ & $+0.534$ & 0.9\%\\
 & 3 & $+0.523$ & $+0.528$ & 0.9\%\\
 & 4 & $+0.515$ & $+0.522$ & 1.3\%\\
\end{tabular}
\end{ruledtabular}
\end{table}

\emph{Two-dimer ring.} On a ring of two dimers an electron can wind around the circumference with only two interdimer hops, a low-order contribution to the shift vector that longer rings suppress. At the charge crossover, where $|X_{n0}|^2=b_1^2/4$ is maximal and the true shift vector vanishes, this winding term produces a narrow spurious peak in the two-dimer ring ($W=+13\times10^{-3}$ at $U=2.5$~meV, against $-0.2\times10^{-3}$ for three and four dimers), compounded by an anticrossing of its bright mode with a dark state (gap $6~\mu$eV). On an open chain, by contrast, the twist is a pure gauge and the shift vector follows from the position operator without winding terms. The open two-dimer chain changes sign smoothly at the crossover ($W=-0.32$, $-0.13$ and $+0.54\times10^{-3}$ at $U=2.49$, 2.50 and 2.51~meV).

\emph{Valley texture.} On rings at the operating point, a winding valley texture changes the weights by about 1\% (by $0.3\%$ for two dimers at $\pi/2$ and by $0.9$--$1.1\%$ for the polarized three-dimer ring at $\pi/3$ and $2\pi/3$), and leaves the line positions, the shift vectors and the exchange unchanged, because the interfering path crosses a weak interdimer bond. At the charge crossover, however, a winding texture closes a loop with the flux and acts as a $\pi$ flux on a two-dimer ring.

\section{Numerical checks}
\label{app:sec:valid}
At $U=U_{12}=0$, the many-body shift weight of open chains of two and three dimers reproduces an independent single-particle calculation to $10^{-16}$. For an isolated dimer, the energies, the covalent and ionic weights, the oscillator strengths and the shift vectors match the analytic $3\times3$ solution to $10^{-15}$, and at $U=0$, $R=-b_1\Delta/(\Delta^2+t_1^2)^{1/2}$ exactly. On an open chain, the twist calculation and the position-operator form \eqref{eq:Ropen} give the same shift weight to eight digits ($W=3.34421\times10^{-3}$ at $U=3$~meV and $-0.12521\times10^{-3}$ at $U=2.5$~meV for two dimers), so that the ring of App.~\ref{app:sec:ring} and the open chains are computed consistently. Finally, open chains of two, three and four dimers agree to within 1.4\% in $W$ throughout the $(1,1)$ regime and to 0.4--0.5\% at the operating point, with shift vectors within $0.001a$. 

\bibliography{references}
\end{document}